\documentclass{article}

\usepackage{arxiv}

\usepackage[utf8]{inputenc} 
\usepackage[T1]{fontenc}    
\usepackage{hyperref}       
\usepackage{url}            
\usepackage{booktabs}       
\usepackage{amsfonts}       
\usepackage{nicefrac}       
\usepackage{microtype}      
\usepackage{lipsum}		
\usepackage{graphicx}
\usepackage[super,sort&compress]{natbib}
\usepackage{doi}
\usepackage{amsmath,amssymb,mathtools}
\usepackage{caption, subcaption}
\usepackage{float}
\usepackage{tabularx}

\title{One-stage binormal random-effects modelling for threshold-based diagnostic test accuracy meta-analysis}

\author{ 
	Yixin Zhao \\
	Department of Statistics and Actuarial Science\\
	University of Waterloo\\
	Waterloo, Ontario, Canada \\
\And
\href{https://orcid.org/0000-0002-3154-3855}{\includegraphics[scale=0.06]{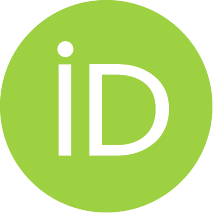}\hspace{1mm}Zelalem F. Negeri}\thanks{Corresponding author: Zelalem F. Negeri, Ph.D., Department of Statistics and Actuarial Science; University of Waterloo, M3 4116; Waterloo, Ontario, Canada N2L 3G1; Tel +1 519 888 4567, ext 41385; Email: znegeri@uwaterloo.ca.} \\
	Department of Statistics and Actuarial Science\\
	University of Waterloo\\
	Waterloo, Ontario, Canada
}

\renewcommand{\shorttitle}{Method for threshold-based DTA meta-analyses}

\begin{document}
\maketitle

\begin{abstract}
Diagnostic test accuracy (DTA) meta-analyses often combine sensitivity and specificity from studies using different thresholds. Standard bivariate random-effects models, such as the bivariate linear mixed model and bivariate generalized linear mixed model, account for heterogeneity but do not explicitly use the numerical thresholds. We propose a one-stage binormal random-effects model that assumes latent independent normal biomarker distributions in the diseased and non-diseased groups, incorporates study-specific thresholds into the binomial likelihood for the observed two-by-two tables, and models between-study heterogeneity through correlated random effects on the biomarker means. Results from real-life and simulated DTA meta-analyses show that the proposed method generally yields more accurate estimates than standard methods and produces clinically interpretable, threshold-specific results.
\end{abstract}


\section{Introduction}
\label{sec:introduction}       
Diagnostic test accuracy (DTA) studies evaluate how well a test distinguishes diseased from non-diseased individuals.\citep{leeflang2008systematic} Meta-analysis of DTA studies is useful and widely used because individual studies can be small in size and differ in population, study design, clinical setting, and test implementation.\citep{leeflang2008systematic, macaskill2010cochrane} Many diagnostic tests are based on continuous biomarkers, scores, or measurements that can be dichotomized at different threshold values.\citep{zweig1993receiver} In practice, however, diagnostic accuracy studies frequently report results at only one prespecified or selected threshold, with the numerical threshold often differing across studies. Consequently, even when studies evaluate the same continuous biomarker, their reported sensitivities and specificities may correspond to different operating points on the underlying receiver operating characteristic (ROC) curve. This creates a particular challenge for meta-analysis of DTA studies since the numerical threshold information may be available, but conventional methods do not explicitly incorporate it. As a result, the relationship between threshold values and diagnostic accuracy remains difficult to characterize, and pooled estimates may not be readily interpretable at a clinically meaningful threshold. Methods that incorporate the actual threshold values are therefore needed to estimate diagnostic accuracy at clinically relevant cutoffs while accounting for between-study heterogeneity. This motivates methods that can describe test performance across thresholds, such as ROC and summary ROC (SROC) curves,\citep{metz1978basic} while also estimating sensitivity and specificity at clinically relevant thresholds.

Standard methods for DTA meta-analysis include the hierarchical summary ROC model and bivariate random-effects models, which jointly synthesize sensitivity and specificity while accounting for their correlation and between-study heterogeneity.\citep{rutter2001hierarchical,reitsma2005bivariate,leeflang2008systematic,eusebi2014latent} The bivariate linear mixed-effects model (BLMM) of \citet{reitsma2005bivariate} can be written as a bivariate generalized linear mixed model (BGLMM) with binomial likelihoods for the numbers of true positives and true negatives,\citep{chu2006bivariate} and later work has shown its close connection with the hierarchical SROC (HSROC) formulation.\citep{harbord2007unification} Although these approaches account for the correlation between sensitivity and specificity and allow for between-study heterogeneity, they generally use one pair of sensitivity and specificity (or the corresponding \(2\times2\) table) per study without incorporating the numerical threshold used to classify participants. Thus, when studies apply different thresholds, the resulting variation in sensitivity and specificity is accommodated indirectly through the between-study distribution and the sensitivity-specificity relationship. The fitted SROC curve consequently describes the relationship between sensitivity and specificity but does not, by itself, identify the diagnostic accuracy corresponding to a particular numerical threshold.\citep{steinhauser2016modelling,zapf2021meta} This limits clinical interpretability when threshold values are available and important for decision-making.

More recent methods have been developed to incorporate threshold information in DTA meta-analysis, particularly when multiple thresholds are reported within individual studies.\citep{steinhauser2016modelling,zapf2021meta,zapf2024meta} These approaches include regression-based models for transformed sensitivity and specificity, Bayesian multinomial random-effects models, time-to-event models, and semiparametric methods. In particular, \citet{steinhauser2016modelling} proposed regression-based approaches that incorporate the threshold as a covariate in models for study-specific sensitivity and specificity. These methods make valuable use of multiple-threshold data, where the observed accuracy estimates at different cutoffs within a study provide information about how diagnostic performance changes with the threshold. Selecting only one threshold from such studies can discard useful information and may introduce bias, particularly when the selected cutoffs are chosen to maximize diagnostic performance in the primary studies.\citep{steinhauser2016modelling,levis2017selective,zapf2021meta} 

However, an important and distinct problem arises when each study reports only one \(2\times2\) table at a single threshold, as is frequently the case in published aggregate-data DTA studies.\citep{riley2015meta} Although the numerical threshold may differ across studies and be available in the published reports, there are no within-study threshold contrasts from which to estimate how sensitivity and specificity change with the cutoff. Consequently, methods developed primarily to exploit multiple thresholds within studies\citep{steinhauser2016modelling} do not directly resolve this problem. In particular, a regression of transformed sensitivity and specificity on threshold across studies must distinguish the threshold association from other sources of between-study variation, without the benefit of within-study threshold information. Conventional bivariate models, by contrast, can accommodate one \(2\times2\) table per study but do not incorporate numerical threshold values. Thus, neither framework directly provides a model that uses the observed counts and the actual study-specific thresholds to estimate diagnostic accuracy on a common, clinically interpretable biomarker scale. A further limitation of regression-based approaches is that modelling threshold effects through linear predictors for transformed sensitivity and specificity does not directly represent the underlying distributions of the diagnostic biomarker in diseased and non-diseased populations. The resulting regression coefficients are not readily interpretable in terms of biomarker distributions, and the implied ROC curve and its area under the curve (AUC) may depend on the chosen link and model specification. These considerations motivate a model that directly links the observed $2\times2$ tables to a latent continuous biomarker and its study-specific threshold.

To address this methodological gap, we propose a one-stage hierarchical binormal random-effects model (BREM) for aggregate-data DTA meta-analysis in which each study reports a single \(2\times2\) table at a known, study-specific threshold. Going beyond current approaches, we assume the diagnostic biomarker within each study follows independent normal distributions in the diseased and non-diseased groups, and that the observed binary test result is generated by applying the study-specific threshold to this latent continuous marker. Between-study heterogeneity is represented through correlated random effects on the means of the two biomarker distributions, rather than directly on transformed sensitivity and specificity. We model the observed $2\times2$ tables directly using binomial likelihoods, and integrate out the study-specific random effects to obtain a marginal likelihood, allowing the numerical threshold values to enter the likelihood explicitly.  Unlike regression-based approaches that model sensitivity and specificity as functions of threshold, BREM directly links the observed diagnostic outcomes to the underlying biomarker distributions. Sensitivity and specificity are consequently derived as probit functions of the biomarker-distribution parameters, allowing the effects of threshold variation to be distinguished from heterogeneity in the underlying biomarker distributions. Under the binormal assumptions, the model also provides analytically tractable ROC curves and AUC measures, with a direct interpretation in terms of the underlying biomarker distributions.

Our proposed BREM approach therefore addresses a common practical situation in DTA evidence synthesis: studies report one \(2\times2\) table each, but use different numerical thresholds for the same continuous diagnostic biomarker. By requiring neither multiple thresholds within studies nor individual participant-level data, the proposed method can use routinely reported aggregate DTA data while retaining the numerical threshold information that conventional bivariate models omit. It estimates sensitivity and specificity at specified biomarker thresholds, provides conditional and marginal ROC summaries, and describes between-study heterogeneity through variation in the underlying biomarker distributions. We assess BREM's finite-sample performance through extensive simulation studies examining the effects of the number of studies, sample sizes, separation between diseased and non-diseased biomarker distributions, between-study variation, and random-effects correlation. We further illustrate its application using two empirical DTA datasets. 

The remainder of the paper is organized as follows. Section \ref{S2} presents two motivating datasets illustrating the type of single-threshold-per-study DTA data addressed by BREM. Section \ref{S3} develops the proposed model and derives its likelihood, threshold-specific accuracy measures, and ROC summaries. Section \ref{S4} describes the simulation design and presents the simulation results, while Section \ref{S5} illustrates the method using the two empirical datasets. Finally, Section \ref{S6} discusses the strengths and limitations of the proposed approach and outlines directions for future research.

\section{Motivating examples} \label{S2}
We consider two DTA datasets with reported threshold information. The first dataset is from a meta-analysis of prostate cancer biomarkers,\citep{shim2022meta} where studies reported diagnostic accuracy for prostate health index (PHI), prostate cancer antigen 3 (PCA3), and 4-kallikrein (4K) at several cutoffs. In this paper, we focus on the 4K subset as a motivating example. The second dataset is from the \texttt{diagmeta}\citep{diagmetaR} \texttt{R} package\citep{R}, which contains studies of fractional exhaled nitric oxide (FENO) for the diagnosis of asthma. Both datasets include threshold-specific two-by-two tables with the numbers of true positives, false positives, false negatives, and true negatives. The complete data tables appear in Appendix Tables A.1 and A.2 of the online \textit{Supplementary Material}, and Table~\ref{Tab1} shows summary statistics for the two datasets.

\begin{figure}[htbp]
    \centering
    
    \begin{minipage}{0.48\textwidth}
        \centering
        \includegraphics[width=\textwidth]{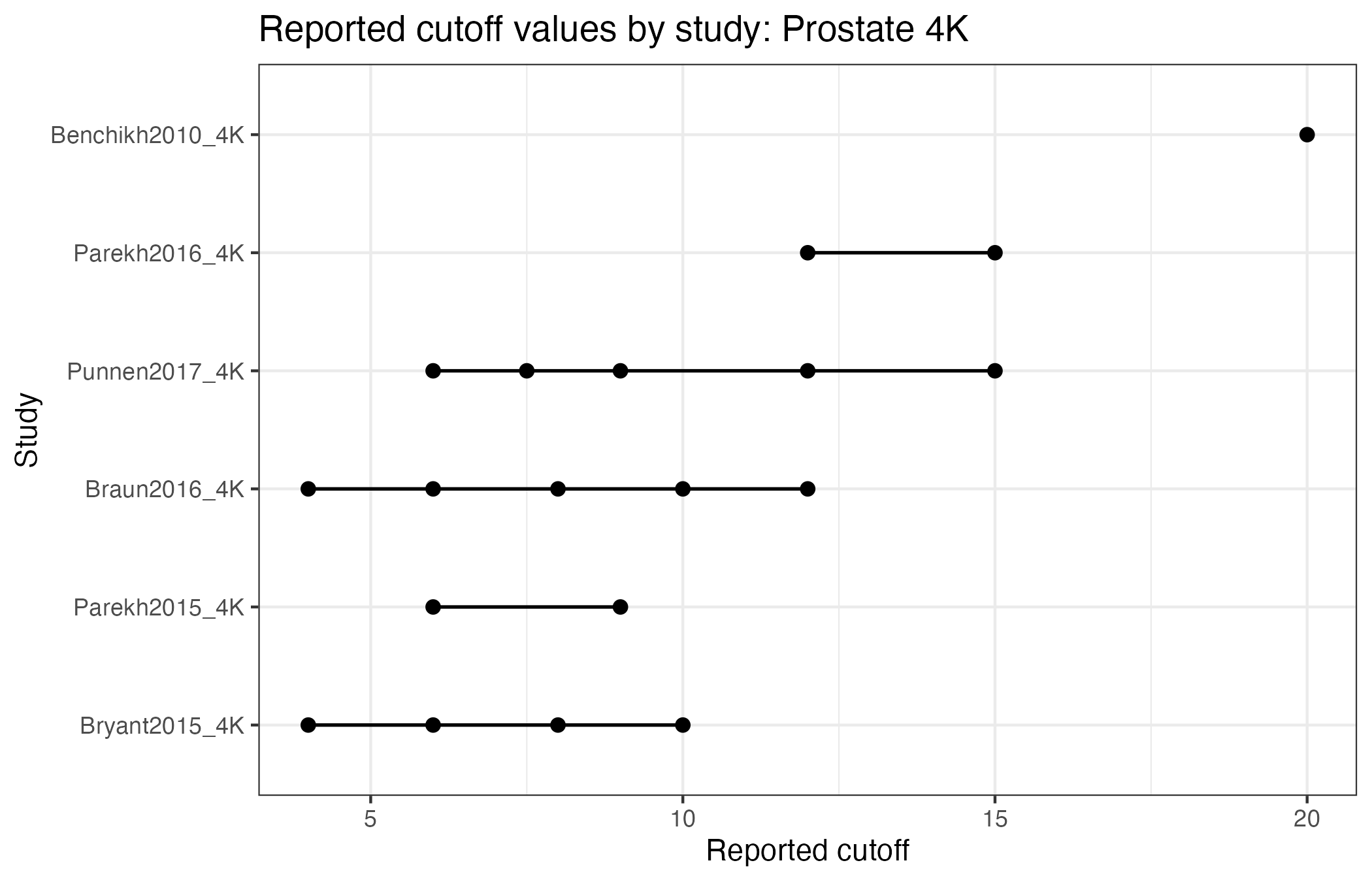}
        \caption*{(a) Prostate 4K dataset}
        \label{fig:cutoff_4k}
    \end{minipage}
    \hfill
    \begin{minipage}{0.48\textwidth}
        \centering
        \includegraphics[width=\textwidth]{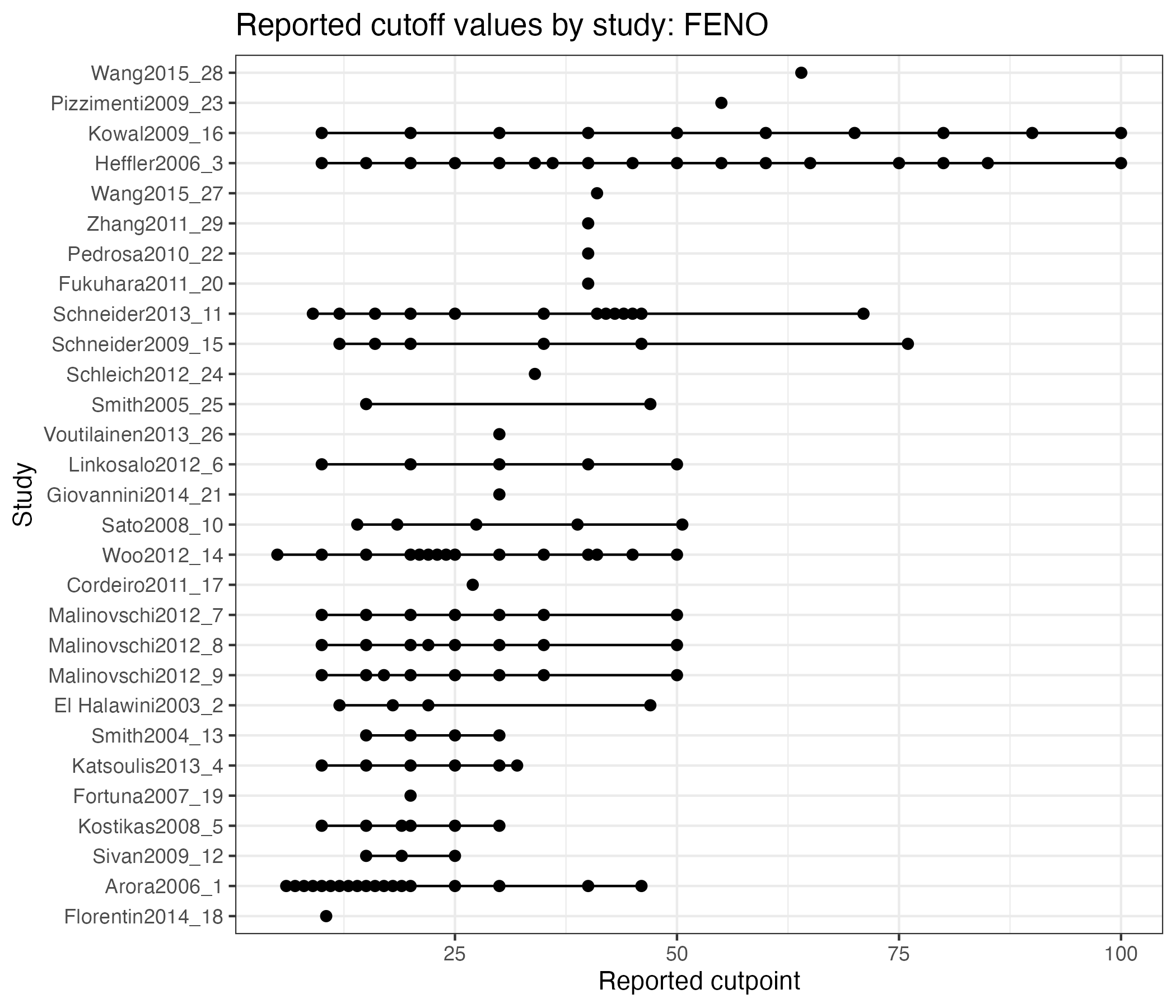}
        \caption*{(b) FENO dataset}
        \label{fig:cutoff_schneider}
    \end{minipage}

\caption{Distribution of reported threshold values by the studies in the (a) Prostate 4K and (b) FENO datasets.}
\label{Fig1}
\end{figure}

Figure~\ref{Fig1} shows the threshold values reported by the studies for the two motivating datasets. Both examples contain substantial variation in cutoff values between studies, and several studies report multiple possible cutoffs. Since sensitivity and specificity depend directly on the cutoff value, different thresholds can lead to different estimates of diagnostic accuracy. In practice, researchers may choose a cutoff based on clinical needs, such as prioritizing sensitivity for screening or specificity for confirmation, or on a data-driven criterion such as the Youden index.

Our proposed model addresses this problem by using the observed two-by-two tables directly while incorporating the selected study-specific threshold values into the likelihood. This allows researchers to estimate threshold-specific sensitivity and specificity and to evaluate diagnostic performance at threshold values relevant to their scientific or clinical question. In Section \ ref {S5}, we illustrate the methods discussed in this paper using these DTA datasets.

\begin{table}
    \caption{Summary characteristics of the two motivating datasets.}
    \label{Tab1}
    \centering
    \begin{tabular}[t]{lll}
    \toprule
    \textbf{Summary statistics} & \textbf{Prostate 4K} & \textbf{FENO}\\
    \midrule
    Number of studies & 6 & 29\\
    Number of threshold-specific tables & 19 & 150\\
    Average diseased sample size & 187.3 & 61.3\\
    Average non-diseased sample size & 712.7 & 94.8\\
    Number of studies with >1 cut-off & 5 & 17\\
    Median cut-offs per study & 3 & 4\\
    Cut-off range & 4--20 & 5--100\\
    Sensitivity range & 0.774--0.986 & 0.094--1.000\\
    Specificity range & 0.106--0.702 & 0.000--1.000\\
    \bottomrule
\end{tabular}
\end{table}

\section{Methodology} \label{S3}
\subsection{Notation and observed data}
Suppose a diagnostic accuracy meta-analysis includes \(K\) independent studies indexed by \(k=1,\ldots,K\). In study \(k\), let \(D_{ik}\in\{0,1\}\) denote the true disease status of participant \(i\), where \(D_{ik}=1\) indicates disease and \(D_{ik}=0\) indicates no disease. Let \(X_{ik}\) denote the continuous diagnostic biomarker and \(t_k\) the numerical threshold used in study \(k\). We define the binary index-test result as \(T_{ik}=I(X_{ik}>t_k)\). The observed data are summarized by a study-specific \(2\times2\) table, as in Table~\ref{Tab2}, with \(TP_k,FN_k,FP_k,TN_k\) denoting the true-positive, false-negative, false-positive and true-negative counts, respectively. The numbers of diseased and non-diseased participants are \(n_{1k}=TP_k+FN_k\) and \(n_{0k}=FP_k+TN_k\), respectively. 

\begin{table}[htbp]
    \centering
    \caption{Study-level \(2\times2\) contingency table for the observed diagnostic test outcomes.} \vspace{0.2 cm}
    \label{Tab2}
    \begin{tabular}{@{}c|cc@{}}
        & \multicolumn{2}{c}{\textbf{Reference Standard}} \\
        \cline{2-3}
        \textbf{Index Test} & $D=1$ & $D=0$ \\
        \hline
        $T=1$ & $TP_k$ & $FP_k$ \\
        $T=0$ & $FN_k$ & $TN_k$ \\
        \hline
    \end{tabular}
\end{table}

\subsection{Existing approaches for comparison}
\subsubsection{Bivariate linear mixed model}
As a standard comparison method, we considered the BLMM approach developed in \citet{reitsma2005bivariate} to jointly synthesize study-specific sensitivity and specificity. The standard BLMM with a logit transformation uses approximate within-study variances and may require an arbitrary Haldane--Anscombe correction when one or more cells of a study-level \(2\times2\) table are zero. These features may lead to misleading inference, particularly for small or sparse studies. We therefore used the exact within-study variance calculation approach proposed by \citet{dabi2026diagnostic}. This approach avoids relying on the conventional asymptotic approximation to the within-study variances and can be used with different transformations. It also reduces the need for continuity corrections when zero cells occur.

For consistency with the proposed model, we index the non-diseased component by \(0\) and the diseased component by \(1\). For study \(k\), define the transformed observed specificity and sensitivity as:
\begin{equation*}
\mathbf{Y}_k
=
\begin{pmatrix}
g(\widehat{Sp}_k)\\
g(\widehat{Se}_k)
\end{pmatrix},
\qquad
\widehat{Sp}_k
=
\frac{TN_k}{TN_k+FP_k},
\qquad
\widehat{Se}_k
=
\frac{TP_k}{TP_k+FN_k},
\end{equation*}
where \(g(\cdot)\) is the logit transformation. The BLMM assumes
\begin{equation*}
\mathbf{Y}_k
\mid
\boldsymbol{\eta}_k
\sim
N_2
\left(
\boldsymbol{\eta}_k,
\mathbf{S}_k
\right),
\end{equation*}
where \(\mathbf{S}_k\) is the within-study variance--covariance matrix
calculated using the exact method of \citet{dabi2026diagnostic}. The
true but latent logit-transformed study-specific specificity and sensitivity satisfy
\begin{equation*}
\boldsymbol{\eta}_k
=
\begin{pmatrix}
\eta_{1k}\\
\eta_{0k}
\end{pmatrix}
\sim
N_2
\left[
\begin{pmatrix}
\mu_1\\
\mu_0
\end{pmatrix},
\boldsymbol{\Sigma}
\right],
\end{equation*}
where $\boldsymbol{\mu} = (\mu_1, \mu_0)^T$ contains the overall logit-transformed sensitivity and specificity, respectively, and $\boldsymbol{\Sigma}=\begin{pmatrix}\sigma_1^2&\rho\sigma_1\sigma_0\\ \rho\sigma_1\sigma_0&\sigma_0^2\end{pmatrix}$ describes between-study heterogeneity and correlation.

The pooled estimates are obtained by back-transforming the estimated fixed effects:
\begin{equation*}
\widehat{Sp}_{\mathrm{BLMM}}
=
\operatorname{g}^{-1}(\widehat{\mu}_0),
\qquad
\widehat{Se}_{\mathrm{BLMM}}
=
\operatorname{g}^{-1}(\widehat{\mu}_1).
\end{equation*}
Although the BLMM accounts for within-study variability, between-study heterogeneity, and the association between sensitivity and specificity, it does not explicitly include the study-specific threshold \(t_k\), so it estimates only a pooled operating point rather than clinically interpretable, threshold-specific sensitivity and specificity when the primary studies used different thresholds.

\subsubsection{Bivariate generalized linear mixed model}
Another standard approach we considered was the BGLMM developed by \citet{chu2006bivariate}. Unlike the BLMM, the BGLMM models the observed true-negative and true-positive counts directly using binomial likelihoods and therefore avoids the within-study normal approximation and the usual need for a
Haldane--Anscombe correction.\citep{dabi2026diagnostic}

For study \(k\), the within-study model is described using two conditionally independent outcomes ($TN_k, TP_k$) given the study-specific random effects
\begin{equation}
TN_k \mid \eta_{0k}
\sim
\operatorname{Binomial}
\left(
n_{0k},
Sp_k
\right),
\qquad
TP_k \mid \eta_{1k}
\sim
\operatorname{Binomial}
\left(
n_{1k},
Se_k
\right).
\end{equation}
The study-specific sensitivity and specificity are modelled using logit links as 
\begin{equation*}
    g(Se_k) = \mu_1 + \eta_{1k}, \qquad
    g(Sp_k) = \mu_0 + \eta_{0k}
\end{equation*}
with correlated random effects
\begin{equation*}
    \begin{pmatrix}
    \eta_{1k}\\
    \eta_{0k}
    \end{pmatrix} \sim N_2
    \left[
    \begin{pmatrix}
    0\\0
    \end{pmatrix},
    \boldsymbol{\Sigma}
    \right].
\end{equation*}
The pooled operating-point estimates are
\begin{equation*}
\widehat{Sp}_{\mathrm{BGLMM}}
=
g^{-1}(\widehat{\mu}_0),
\qquad
\widehat{Se}_{\mathrm{BGLMM}}
=
g^{-1}(\widehat{\mu}_1).
\end{equation*}
The BGLMM retains the binomial sampling structure of the original two-by-two tables, yet numerical estimation may encounter convergence or boundary problems when the number of studies is small, or the data are sparse.\citep{dabi2026diagnostic} In addition, similarly to BLMM, the numerical threshold \(t_k\) is not explicitly modelled, so the BGLMM provides a pooled sensitivity--specificity operating point rather than accuracy estimates indexed by threshold, when the meta-analysis includes primary studies with differing thresholds. Because the marginal likelihood does not have a closed-form expression, numerical approximation is required for parameter estimation, and common approaches include adaptive Gauss--Hermite quadrature, the Laplace approximation, and penalized iteratively reweighted least squares (which we implemented in this paper), whose performance may differ particularly in sparse DTA meta-analyses.\citep{zhao2024evaluation}

\subsubsection{Multiple-threshold Common random-intercept model}
Finally, we used the common random-intercept model (CRIM) approach in \citet{steinhauser2016modelling}, referred to as the CI model in their paper and implemented in the \texttt{diagmeta}\citep{diagmetaR} \texttt{R} package as another comparison method. The method models transformed threshold-specific sensitivity and specificity as linear functions of the numerical cutoff. Under a normal biomarker distribution,
\[
\Phi^{-1}\{Sp(t)\}
=
\frac{t-\mu_0}{\sigma_0},
\qquad
\Phi^{-1}\{1-Se(t)\}
=
\frac{t-\mu_1}{\sigma_1}.
\]
Furthermore, the CRIM specifies that
\[
\Phi^{-1}
\left(
\frac{TN_{kj}}{n_{0k}}
\right)
=
\alpha_0+a_k+\beta_0 t_{kj}+e_{kj},
\]

\[
\Phi^{-1}
\left(
\frac{FN_{kj}}{n_{1k}}
\right)
=
\alpha_1+a_k+\beta_1 t_{kj}+f_{kj},
\]

\[
a_k\sim N(0,\sigma_a^2),
\]
where $j$ indexes the number of thresholds per study. Under the CRIM, the diseased and non-diseased groups have separate fixed intercepts and slopes but share one study-level random intercept. Thus, the CRIM assumes that between-study heterogeneity shifts the location of both the diseased and non-diseased biomarker distributions equally in the same direction, while keeping the shape or spread constant across studies. After back-transformation, the model provides threshold-specific sensitivity and specificity, an SROC curve, and a Youden-optimal threshold.

We also considered the alternative random-effects specifications proposed by \citet{steinhauser2016modelling}. However, because each study contributed only one threshold in our context, the available data did not provide repeated within-study threshold measurements to estimate study-specific random slopes. We therefore used the CRIM, since it had the lowest rates of non-convergence warnings and negative-slope errors in \citet{steinhauser2016modelling}'s simulation study. Finally, we allowed unequal residual variances between the diseased and non-diseased groups, corresponding to the unequal-variance specification implemented in the \texttt{diagmeta} package.\citep{diagmetaR}

\subsection{Proposed binormal random-effects model}
In this subsection, we describe our proposed one-stage hierarchical BREM for aggregate-data meta-analysis of DTA studies.

\subsubsection{Within-study binormal biomarker model}

Within study \(k\), we assume that the diagnostic biomarker follows independent normal distributions in both the non-diseased and diseased groups, that is, 
\begin{equation*}
X_{ik}\mid D_{ik}=0 \sim N(\mu_{0k},\tau_0^2),
\end{equation*}
and
\begin{equation*}
X_{ik}\mid D_{ik}=1 \sim N(\mu_{1k},\tau_1^2),
\end{equation*}
where \(\mu_{0k}\) and \(\mu_{1k}\) are the study-specific biomarker means, and \(\tau_0\) and \(\tau_1\) are the within-study standard deviations in the non-diseased and diseased groups, respectively. We consider two specifications of these within-study scale parameters. In the original fixed-$\tau$ formulation (BREM-F), $\tau_0$ and $\tau_1$ are treated as prespecified constants. In the extended estimated-$\tau$
formulation (BREM-E), $\tau_0$ and $\tau_1$ are common across studies but are estimated jointly with the population means and between-study random-effects parameters.

In both settings, we can express sensitivity and specificity as functions of the study-specific threshold value \(t_k\). Given the definition of sensitivity,
\begin{equation}
Se_k(t_k)=P(T_{ik}=1\mid D_{ik}=1)
        =P(X_{ik}>t_k\mid D_{ik}=1)
        = 1 - P(X_{ik} \leq t_k\mid D_{ik}=1)
        = 1 - \Phi\!\left(\frac{t_k - \mu_{1k}}{\tau_1}\right) 
\end{equation}
where \(\Phi(\cdot)\) is the standard normal cumulative distribution function.

Similarly,
\begin{equation}
    Sp_k(t_k)=P(T_{ik}=0\mid D_{ik}=0)
        =P(X_{ik}\leq t_k\mid D_{ik}=0) = \Phi\!\left(\frac{t_k - \mu_{0k}}{\tau_0}\right).
\end{equation}

\subsubsection{Between-study random-effects model}

To account for the apparent between-study heterogeneity in DTA studies, we assume that study-specific biomarker means (random effects) follow a bivariate normal distribution, that is,
\begin{equation*}
\begin{pmatrix}
\mu_{0k}\\
\mu_{1k}
\end{pmatrix}
\sim
N_2
\left[
\begin{pmatrix}
\mu_0\\
\mu_1
\end{pmatrix},
\boldsymbol{\Sigma}
\right],
\end{equation*}
where
\begin{equation*}
\boldsymbol{\Sigma}=
\begin{pmatrix}
\sigma_0^2 & \rho\sigma_0\sigma_1\\
\rho\sigma_0\sigma_1 & \sigma_1^2
\end{pmatrix}.
\end{equation*}
The parameters \(\mu_0\) and \(\mu_1\) represent the overall biomarker means in the non-diseased and diseased groups, respectively. The parameters \(\sigma_0^2\) and \(\sigma_1^2\) describe between-study variability, and \(\rho\) describes the between-study correlation between the two biomarker means. This specification of the between-study random-effects structure is identical for BREM-F and BREM-E.

\subsubsection{One-stage marginal likelihood}
Given the observed \(2 \times 2 \) table for DTA studies, if we condition on \(\mu_{1k}\) and \(\mu_{0k}\), the number of true positives have the distribution  
    $TP_k\mid \mu_{1k} \sim \mathrm{Binomial}\{n_{1k},Se_k(t_k)\}$, 
and the number of true negatives follows
    $TN_k\mid \mu_{0k} \sim \mathrm{Binomial}\{n_{0k},Sp_k(t_k)\}$. 
Equivalently, we obtain the numbers of false negative and false positive results by subtraction: \(FN_k=n_{1k}-TP_k\) and \(FP_k=n_{0k}-TN_k\). Then, from the binomial probability mass function, we have (after omitting the threshold values for brevity)
\begin{equation*}
    P(TP_k \mid \mu_{1k})=\binom{n_{1k}}{TP_k}Se_k^{TP_k}(1-Se_k)^{FN_k} \quad \quad 
\text{and} \quad \quad 
    P(TN_k \mid \mu_{0k}) = \binom{n_{0k}}{TN_k}Sp_k^{TN_k}(1-Sp_k)^{FP_k}.
\end{equation*}
Assuming the independence of the diseased and non-diseased groups, the conditional likelihood contribution of study \(k\) is the multiplication of the above two components:  
\begin{align*} 
L_k(\mu_{0k},\mu_{1k}) &= \binom{n_{1k}}{TP_k} Se_k(t_k)^{TP_k} \{1-Se_k(t_k)\}^{FN_k} \binom{n_{0k}}{TN_k} Sp_k(t_k)^{TN_k} \{1-Sp_k(t_k)\}^{FP_k} \\ 
&= \binom{n_{1k}}{TP_k} \left\{ \Phi\left(\frac{\mu_{1k}-t_k}{\tau_1}\right) \right\}^{TP_k} \left\{ 1-\Phi\left(\frac{\mu_{1k}-t_k}{\tau_1}\right) \right\}^{FN_k} \\
&\qquad \times \binom{n_{0k}}{TN_k} \left\{ \Phi\left(\frac{t_k-\mu_{0k}}{\tau_0}\right) \right\}^{TN_k} \left\{ 1-\Phi\left(\frac{t_k-\mu_{0k}}{\tau_0}\right) \right\}^{FP_k}. 
\end{align*}

Since the study-specific means \((\mu_{0k},\mu_{1k})\) are unobserved random effects, the marginal likelihood contribution from study \(k\) can be obtained by integrating over their random effects distribution:
\begin{equation*} 
    L_k(\theta) = \int_{-\infty}^{\infty} \int_{-\infty}^{\infty} L_k(\mu_{0k},\mu_{1k}) \phi_2(\mu_{0k},\mu_{1k};\boldsymbol{\mu},\boldsymbol{\Sigma}) \,d\mu_{0k}\,d\mu_{1k}, 
    \end{equation*} 
where \(\phi_2(\cdot;\boldsymbol{\mu},\boldsymbol{\Sigma})\) denotes the bivariate normal density and \( \boldsymbol{\mu}=(\mu_0,\mu_1)^\top \).

Assuming independence across studies, we can finally get the full marginal likelihood as 
    $L(\boldsymbol{\theta})=\prod_{k=1}^K L_k(\boldsymbol{\theta})$, 
and the corresponding log-likelihood as
\begin{equation}\label{eq:loglik}
    \ell(\boldsymbol{\theta})=\sum_{k=1}^K \log L_k(\boldsymbol{\theta}).
\end{equation} 
For BREM-F, the unknown parameter vector is
$
\boldsymbol{\theta}_{F}
=
(\mu_0,\mu_1,\sigma_0,\sigma_1,\rho)^\top,
$
with $\tau_0$ and $\tau_1$ treated as fixed constants. For BREM-E, the parameter vector is extended to
$
\boldsymbol{\theta}_{E}
=
(\mu_0,\mu_1,\sigma_0,\sigma_1,\rho,\tau_0,\tau_1)^\top,
$
where $\tau_0>0$ and $\tau_1>0$ are estimated jointly with the other model parameters. The form of the marginal likelihood is otherwise unchanged for the two BREM specifications. Compared with previous standard methods, our proposed BREM uses a one-stage likelihood because it is constructed directly from the observed two-by-two tables rather than from estimated and transformed study-level sensitivity and specificity.

\subsubsection{Estimation algorithm}
\textbf{Initial values}\\
For both BREM specifications, we obtained initial values using data-driven procedures based on the observed study-specific \(2\times2\) tables and thresholds. To initialize the calculations, we first obtained continuity-adjusted estimates of sensitivity and specificity for study \(k\):
\[
\widetilde{Se}_k =
\frac{TP_k+0.5}{n_{1k}+1}
\qquad \text{and} \qquad 
\widetilde{Sp}_k =
\frac{TN_k+0.5}{n_{0k}+1},
\]
where \(n_{1k}\) and \(n_{0k}\) are as defined earlier. These adjusted proportions were used only to construct starting values and did not modify the observed counts used in the likelihood.

For BREM-E, the probit-transformed proportions were regressed separately on the study-specific threshold:
\[
t_k \sim \Phi^{-1}(\widetilde{Sp}_k)
\qquad \text{and} \qquad
t_k \sim \Phi^{-1}(\widetilde{Se}_k).
\]
We used the intercepts from these regressions to initialize the population means \(\mu_0\) and \(\mu_1\), respectively, and the absolute values of the corresponding slopes to initialize the within-study scale parameters \(\tau_0\) and \(\tau_1\). The initial between-study covariance matrix was taken to be diagonal, with both variances set to the larger of the empirical variance of the study-specific thresholds and one. We used prespecified fallback values when the regression-based estimates were unavailable or numerically unsuitable.

For BREM-F, where \(\tau_0\) and \(\tau_1\) are fixed, we instead reconstructed approximate study-specific latent means using the probit relationships implied by the model (see Section \ref{S3.4}):
\[
\widehat{\mu}_{0k}^{(0)}
=
t_k-\tau_0\Phi^{-1}(\widetilde{Sp}_k)
\qquad \text{and} \qquad
\widehat{\mu}_{1k}^{(0)}
=
t_k+\tau_1\Phi^{-1}(\widetilde{Se}_k).
\]
We calculated the initial population means as the averages of these study-specific quantities, and we obtained the initial between-study covariance matrix from their empirical covariance, with a small diagonal adjustment to ensure positive definiteness.
\vspace{0.1 in}

\noindent
\textbf{Maximum likelihood estimation}\\
To obtain maximum likelihood (ML) estimates of the proposed BREM parameters, we fitted the model using a hybrid approach combining the expectation-maximization (EM) algorithm\citep{dempster1977maximum, moon1996expectation} with direct maximization of the marginal log-likelihood using the bounded L-BFGS-B quasi-Newton algorithm.\citep{nash2018compact} We employed the following approach for both BREM-F and BREM-E. The only difference is that for BREM-F, the iterative algorithm updates $(\mu_0,\mu_1,\sigma_0,\sigma_1,\rho)$ while holding
$(\tau_0,\tau_1)$ fixed. For BREM-E, the algorithm is extended to update the two common within-study scale parameters in addition to the population means and between-study covariance parameters. Thus, we jointly estimate seven parameters.

First, we used an EM algorithm for BREM-F and an expectation-conditional maximization (ECM) algorithm for BREM-E to obtain starting values for direct optimization. In the E-step, we approximated the posterior moments conditional on the observed two-by-two tables using Gauss-Hermite quadrature\citep{abramowitz1964handbook} with $15$ quadrature nodes, and in the M-step, we updated the population mean vector and between-study covariance matrix. For BREM-E, the ECM algorithm additionally updates $\tau_0$ and $\tau_1$ through conditional maximization. These updates use an analytic Newton procedure on the log scale, with a Brent optimization fallback. The iterative algorithms use a damped update with step-size reduction to prevent decreases in the observed-data log-likelihood. Convergence is assessed using both the change in the observed-data log-likelihood and the scaled change in the parameter estimates. We allowed $1,000$ iterations and used a tolerance of $10^{-4}$.

We used the EM and ECM estimates as starting values rather than accepting them directly as the final ML estimates. After these iterative procedures, we always performed bounded multistart L-BFGS-B optimization of the marginal log-likelihood, regardless of whether the EM or ECM algorithm met its convergence criterion. The starting values included the final EM or ECM iterate and additional deterministic starting values designed to explore alternative regions of the parameter space, including different initial levels of between-study heterogeneity. Among the numerically converged optimization candidates with finite observed-data log-likelihoods, we retained the estimate with the largest observed-data log-likelihood. If no direct optimization candidate converged successfully, the fit was treated as unsuccessful rather than accepting the final EM or ECM iterate as the ML estimate.

\subsection{Model-based diagnostic accuracy measures}\label{S3.4}
\subsubsection{Threshold-specific sensitivity and specificity}

After fitting the proposed BREM, we can estimate sensitivity and specificity at any threshold \(t\) within a clinically relevant range using the estimated model parameters. We evaluate conditional sensitivity and specificity at the estimated population mean values of the study-specific biomarker means
\begin{equation*}
\widehat{Se}_{\mathrm{cond}}(t)
=
\Phi\left(\frac{\widehat{\mu}_1-t}{\tau_1}\right), \quad 
\widehat{Sp}_{\mathrm{cond}}(t)
=
\Phi\left(\frac{t-\widehat{\mu}_0}{\tau_0}\right).
\end{equation*}
To account for between-study heterogeneity, we also define marginal sensitivity and specificity by averaging the study-specific probabilities over the random-effects distribution.

\begin{equation*}
Se_{\mathrm{marg}}(t)
=
E\left[
\Phi\left(\frac{\mu_{1k}-t}{\tau_1}\right)
\right], \quad Sp_{\mathrm{marg}}(t)
=
E\left[
\Phi\left(\frac{t-\mu_{0k}}{\tau_0}\right)
\right].
\end{equation*}
Since for the standard normal cumulative distribution function, we have \(E\{\Phi(a+bZ)\}=\Phi\{a/(1+b^2)^{1/2}\}\), we can then obtain the pooled estimates as:
\begin{equation}
\widehat{Se}_{\mathrm{marg}}(t)
=
\Phi\left(
\frac{\widehat{\mu}_1-t}
{\sqrt{\tau_1^2+\widehat{\sigma}_1^2}}
\right), \quad 
\widehat{Sp}_{\mathrm{marg}}(t)
=
\Phi\left(
\frac{t-\widehat{\mu}_0}
{\sqrt{\tau_0^2+\widehat{\sigma}_0^2}}
\right).
\end{equation}
For both conditional and marginal estimates, \(\tau_0\) and \(\tau_1\) are prespecified under BREM-F or replaced by their ML estimates under BREM-E.

\subsubsection{ROC, SROC and AUC}
By varying the threshold value \(t\) over a clinically suitable range, we can also obtain a continuum of operating points \(\{1-\widehat{Sp}(t), \widehat{Se}(t)\}\), which defines the ROC curve. The corresponding curve based on the marginal quantities gives the SROC. ROC and SROC curves are useful because they describe the trade-off between sensitivity and specificity across thresholds.\citep{hanley1982meaning, walter2002properties} In DTA meta-analysis, different studies may use different cutoff values, so a single pooled sensitivity and specificity may be difficult to interpret. Our proposed BREM naturally yields ROC and SROC curves that provide a threshold-based summary of diagnostic performance, allowing researchers to evaluate how the test behaves under different clinical priorities.

Let $u=1-Sp(t)$ denote the false positive rate. For the conditional ROC curve, let
\begin{equation*}
u
=
1-Sp_{\mathrm{cond}}(t)
=
\Phi\left(\frac{\widehat{\mu}_0-t}{\tau_0}\right).
\end{equation*}
Solving for \(t\) gives
\begin{equation*}
t=\widehat{\mu}_0-\tau_0\Phi^{-1}(u).
\end{equation*}
Substituting this into the conditional sensitivity function gives
\begin{equation*}
ROC_{\mathrm{cond}}(u)
=
\Phi\left\{
\frac{\widehat{\mu}_1-\widehat{\mu}_0}{\tau_1}
+
\frac{\tau_0}{\tau_1}\Phi^{-1}(u)
\right\},
\qquad 0<u<1.
\end{equation*}
Similarly, we can derive the marginal SROC curve by replacing the within-study standard deviations with the marginal standard deviations. Let
\begin{equation*}
s_0^2=\tau_0^2+\widehat{\sigma}_0^2,
\qquad
s_1^2=\tau_1^2+\widehat{\sigma}_1^2.
\end{equation*}
Then
\begin{equation*}
SROC_{\mathrm{marg}}(u)
=
\Phi\left\{
\frac{\widehat{\mu}_1-\widehat{\mu}_0}{s_1}
+
\frac{s_0}{s_1}\Phi^{-1}(u)
\right\},
\qquad 0<u<1.
\end{equation*}
The conditional ROC curve describes the operating characteristics at the population mean values of the study-specific biomarker means, whereas the marginal SROC summarizes the operating characteristics averaged over the between-study random-effects distribution.

The AUC is another useful measurement because it provides a single overall summary of the discriminative ability of a diagnostic test across all possible thresholds.\citep{walter2002properties} Under the proposed BREM, the AUC can be interpreted as the probability that a randomly selected diseased participant has a larger latent biomarker value than a randomly selected non-diseased participant. That is,
\[
AUC = P(X_1 > X_0),
\]
where \(X_1\) and \(X_0\) denote the latent biomarker values of the diseased and non-diseased populations, respectively.

As set before, the diseased and non-diseased biomarker distributions are
$X_1 \sim N(\mu_1,\tau_1^2)$ and $X_0 \sim N(\mu_0,\tau_0^2),$
and since $X_1-X_0 \sim N(\mu_1-\mu_0,\tau_1^2+\tau_0^2)$, the conditional AUC is
\[
AUC_{\mathrm{cond}}
=
P(X_1-X_0>0)
=
\Phi\left(
\frac{\mu_1-\mu_0}
{\sqrt{\tau_1^2+\tau_0^2}}
\right).
\]
After fitting the proposed BREM, we can estimate the conditional AUC using the estimated BREM parameters as:
\[
\widehat{AUC}_{\mathrm{cond}}
=
\Phi\left(
\frac{\widehat{\mu}_1-\widehat{\mu}_0}
{\sqrt{\tau_1^2+\tau_0^2}}
\right).
\]
Similar to the marginal SROC, the marginal AUC also incorporates heterogeneity between studies in biomarker distributions
$
X_0 \sim N(\mu_0,s_0^2)
\text{ and }
X_1 \sim N(\mu_1,s_1^2),$ resulting in the following expression:
\[
AUC_{\mathrm{marg}}
=
\Phi\left(
\frac{\mu_1-\mu_0}
{\sqrt{s_1^2+s_0^2}}
\right) = \Phi\left(
\frac{\mu_1-\mu_0}
{\sqrt{\tau_1^2+\tau_0^2+\sigma_1^2+\sigma_0^2}}
\right),
\]
which, upon replacing the parameters by their estimates, gives the corresponding marginal AUC estimate.

As noted before, for both conditional and marginal ROC, SROC and AUC, \(\tau_0,\tau_1\) are either prespecified under BREM-F or replaced by their ML estimates under BREM-E. The marginal AUC represents the probability that a randomly selected diseased individual from the marginal diseased population has a higher biomarker value than an independently selected non-diseased individual from the marginal non-diseased population. This measure integrates over the between-study distributions of the biomarker means and corresponds to the area under the marginal SROC curve. It differs from the expected study-specific AUC, which compares diseased and non-diseased individuals within the same study and therefore accounts for the correlation between the study-specific biomarker means. 

\subsection{Uncertainty estimation}
\subsubsection{Observed information and delta-method confidence intervals}
Let \(\widehat{\boldsymbol{\theta}}\) denote the estimator of the BREM parameter vector and let \(\widehat{V}_{\boldsymbol{\theta}}\) denote its estimated covariance matrix.  \(\widehat{V}_{\theta}\) is approximated from the inverse of the observed information matrix:
\[
\widehat{\mathrm{V}}(\widehat{\boldsymbol{\theta}})
=
\left[
\nabla^2_{\theta}\{-\ell(\boldsymbol{\theta})\}
\bigg|_{\boldsymbol{\theta}=\hat{\boldsymbol{\theta}}}
\right]^{-1},
\]
where $\ell(\boldsymbol{\theta})$ is the full marginal log-likelihood of the proposed BREM given in \eqref{eq:loglik}.

In the simulation study, sensitivity and specificity were evaluated at the true marginal Youden-optimal threshold for each data-generating setting. We calculated this threshold from the generating parameters and held it constant across replications within a setting. We constructed delta-method confidence intervals (CIs) at this common threshold, allowing us to compare methods at the same operating point. Let \(p(\boldsymbol{\theta})\) denote a fitted sensitivity or specificity value at a given threshold, and let \(\widehat{p}=p(\widehat{\boldsymbol{\theta}})\). Once we estimated the covariance matrix of the BREM parameters from the Hessian of the negative log-likelihood as described above, we applied the delta method to the transformed quantity \(\operatorname{logit}\{p(\boldsymbol{\theta})\}\) as follows:
\[
\widehat{\mathrm{V}}
\left[
\operatorname{logit}\{\widehat{p}\}
\right]
=
\nabla \operatorname{logit}\{p(\widehat{\boldsymbol{\theta}})\}^{T}
\widehat{V}_{\boldsymbol{\theta}}
\nabla \operatorname{logit}\{p(\widehat{\boldsymbol{\theta}})\},
\]
where
\[
\nabla \operatorname{logit}\{p(\widehat{\boldsymbol{\theta}})\}
=
\frac{\nabla p(\widehat{\boldsymbol{\theta}})}
{\widehat{p}(1-\widehat{p})},
\]
and $\nabla p(\widehat{\boldsymbol{\theta}})$ is the gradient (vector of partial derivatives) of sensitivity or specificity with respect to the BREM parameters. For numerical optimization and uncertainty estimation, we represented positive scale parameters on a logarithmic scale and the correlation parameter on the Fisher \(z\) scale. We evaluated the observed information matrix and the gradients used in the delta-method calculations with respect to this transformed parameter vector.

After obtaining the covariance matrix for the transformed parameters, we formed a Wald-type CI on the logit scale and transformed it back to the probability scale. That is, the \(100(1-\alpha)\%\) CI becomes
\[
\left[
\operatorname{logit}^{-1}
\left\{
\operatorname{logit}(\widehat{p})-
z_{1-\alpha/2}\widehat{SE}_{\operatorname{logit}}
\right\},
\operatorname{logit}^{-1}
\left\{
\operatorname{logit}(\widehat{p})+
z_{1-\alpha/2}\widehat{SE}_{\operatorname{logit}}
\right\}
\right],
\]
where
\[
\widehat{SE}_{\operatorname{logit}}
=
\sqrt{
\nabla g(\widehat{\boldsymbol{\theta}})^{\mathsf T}
\widehat{\operatorname{V}}(\widehat{\boldsymbol{\theta}})
\nabla g(\widehat{\boldsymbol{\theta}})
},
\]
with
$
g(\boldsymbol{\theta})
=
\operatorname{logit}\{p(\boldsymbol{\theta})\},
$
and \(\nabla g(\widehat{\boldsymbol{\theta}})\) denotes the gradient of the logit-transformed probability with respect to the transformed parameter vector, evaluated at \(\widehat{\boldsymbol{\theta}}\).

This construction ensures that the confidence limits remain within the unit interval \([0,1]\). For each simulation replicate, we applied this procedure to the fitted conditional and marginal sensitivity and specificity at each threshold in the evaluation grid. We calculated the empirical CP of the 95\% CI by comparing the resulting CI with the corresponding true parameter value under the data-generating model.

\subsubsection{Bootstrap confidence bands}
For real-data analysis, we obtained the pointwise confidence bands for the fitted ROC and SROC curves using a parametric bootstrap procedure. Specifically, we generated \(B=200\) bootstrap meta-analytic datasets from the fitted BREM. The proposed BREM was refitted to each bootstrap dataset, and the fitted ROC and SROC curves were evaluated on a common grid of false positive rate values, denoted by \(\mathcal{U}\). For each \(u\in\mathcal{U}\), the lower and upper limits of the pointwise \(100(1-\alpha)\%\) confidence band were calculated as the empirical \(\alpha/2\) and \(1-\alpha/2\) quantiles of the bootstrap fitted curves:
\[
L(u)=Q_{\alpha/2}\{ROC^{(b)}(u): b=1,\ldots,B\},
\]
and
\[
U(u)=Q_{1-\alpha/2}\{ROC^{(b)}(u): b=1,\ldots,B\},
\]
where \(ROC^{(b)}(u)\) is the fitted ROC or SROC curve from the \(b\)-th bootstrap sample. We note that these bands are interpreted as pointwise confidence bands, not simultaneous confidence bands.

\section{Simulation Studies} \label{S4}
\subsection{Simulation design}

We conducted an extensive simulation study to evaluate the performance of the two proposed BREM specifications and three comparison methods for DTA meta-analysis with study-specific thresholds. The simulation study followed a factorial design. We varied the number of studies, diagnostic separation, between-study heterogeneity, random-effects correlation, study sample size, and within-study biomarker variability. For each setting, meta-analytic data were generated under the binormal random-effects model, and all five methods (BREM-F, BREM-E, BLMM, BGLMM, CRIM) were fitted to the resulting two-by-two tables. Table~\ref{tab:sim_design} summarizes the simulation factors. The numerical thresholds were independently generated from $\operatorname{Uniform}(4,20)$, reflecting the range of reported cutoffs in the prostate 4K dataset. In total, the factorial design contained
$
5 \times 3^3 \times 2^2 = 540
$
simulation settings, with $R=1000$ replications per setting.

\begin{table}[htbp]
\centering
\caption{Factorial simulation design, where each simulation setting is
defined by one combination of the listed parameter values.} \vspace{0.2 cm}
\label{tab:sim_design}
\small
\setlength{\tabcolsep}{5pt}
\renewcommand{\arraystretch}{1.15}

\begin{tabularx}{\textwidth}{
    >{\raggedright\arraybackslash}p{0.17\textwidth}
    >{\raggedright\arraybackslash}p{0.30\textwidth}
    >{\raggedright\arraybackslash}X
}
\toprule
Parameter & Values & Interpretation \\
\midrule

$K$
& $5,\ 10,\ 20,\ 50,\ 100$
& Number of diagnostic studies \\

$(\mu_0,\mu_1)$
& $(8,11),\ (8,14),\ (8,17)$
& Weak, moderate, and strong diagnostic separation \\

$(\sigma_0,\sigma_1)$
& $(1,1),\ (1.5,2),\ (3,3)$
& Low, moderate, and high between-study standard deviation \\

$\rho$
& $-0.85,\ -0.25,\ 0.85$
& Correlation between study-specific latent biomarker means \\

$(E[n_0],E[n_1])$
& $(50,50),\ (100,150)$
& Mean non-diseased and diseased study sample sizes \\

$(\tau_0,\tau_1)$
& $(4,5),\ (12,25)$
& Within-study biomarker standard deviations \\

$t_k$
& $\operatorname{Uniform}(4,20)$
& Study-specific numerical threshold \\

\bottomrule
\end{tabularx}
\end{table}

\subsection{Data-generating mechanism}
Within each replication, we generated DTA meta-analytic data as follows:

\begin{enumerate}

    \item For each study $k=1,\ldots,K$, a numerical threshold was generated
    independently as
    \[
    t_k\sim\operatorname{Uniform}(4,20).
    \]

    \item The study-specific latent biomarker means were generated from
    \[
    \begin{pmatrix}
    \mu_{0k}\\
    \mu_{1k}
    \end{pmatrix}
    \sim
    N_2
    \left(
    \begin{pmatrix}
    \mu_0\\
    \mu_1
    \end{pmatrix},
    \boldsymbol{\Sigma}
    \right), \; \text{where} \;  \boldsymbol{\Sigma}
    =
    \begin{pmatrix}
    \sigma_0^2 & \rho\sigma_0\sigma_1\\
    \rho\sigma_0\sigma_1 & \sigma_1^2
    \end{pmatrix}.
    \]

    \item Conditional on the generated latent means and threshold, the true study-specific sensitivity and specificity were set to
    \[
    Se_k
    =
    \Phi\left(
    \frac{\mu_{1k}-t_k}{\tau_1}
    \right),
    \qquad
    Sp_k
    =
    \Phi\left(
    \frac{t_k-\mu_{0k}}{\tau_0}
    \right).
    \]

    \item The study-specific sample sizes were generated from the Poisson distribution as
    \[
      n_{1k}\sim\operatorname{Poisson}(n_1),
      \qquad
      n_{0k}\sim\operatorname{Poisson}(n_0)
    \]
    
    \item The observed true-positive and true-negative counts were generated independently as
    \[
    TP_k\sim\operatorname{Binomial}(n_{1k},Se_k),
    \qquad
    TN_k\sim\operatorname{Binomial}(n_{0k},Sp_k),
    \]
    and the remaining counts were obtained as
    \[
    FN_k=n_1-TP_k,
    \qquad
    FP_k=n_0-TN_k.
    \]
    Thus, each study contributed one numerical threshold and one corresponding two-by-two table.

    \item We fitted the five methods described above to each generated meta-analysis. For BREM-F, we fixed the within-study standard deviations $(\tau_0,\tau_1)$ at the prespecified values defining the simulation setting, either $(4,5)$ or $(12,25)$. For BREM-E, $\tau_0$ and $\tau_1$ were instead estimated jointly with the remaining model parameters.
\end{enumerate}

\subsection{Estimation and performance assessment}
All simulations and real-data analyses were conducted using \texttt{R} version \texttt{<4.4.3>}.\citep{R} We implemented the BREM models using custom \texttt{R} functions. Gaussian quadrature nodes and weights were obtained using the \texttt{statmod} package version \texttt{<1.5.1>}\citep{rstatmod}, and bivariate normal random variables were generated using
the \texttt{MASS} package version \texttt{<7.3.64>}.\citep{rmass} The BLMM was fitted using the \texttt{mvmeta} package version \texttt{1.0.3},\citep{rmvmeta} and the BGLMM was fitted using the \texttt{glmer()} function from the \texttt{lme4} package version \texttt{1.1-37}.\citep{bates2015lme4} The CRIM was fitted using the \texttt{diagmeta} package.\citep{diagmetaR} Data manipulation and graphical summaries used \texttt{dplyr}, \texttt{tidyr}, and \texttt{ggplot2}.\citep{rdplyr,rtidyr,rggplot2}

The main performance metrics\citep{burton2006design, morris2019using} we considered were bias, root mean squared error (RMSE), CI width, empirical 95\% coverage probability (CP), convergence rate, and usable-fit rate. We assessed numerical convergence using the convergence information returned by each estimation procedure. A replication was classified as successfully converged when the corresponding fitting procedure reported convergence code 0. We calculated the convergence rate as the proportion of all attempted replications that converged successfully. We calculated the usable-fit rate as the proportion of all attempted fits that converged and yielded finite sensitivity and specificity estimates within the unit interval. We calculated bias and root mean squared error (RMSE) using successfully converged replications with finite parameter estimates. We calculated coverage probabilities (CPs) among successfully converged replications with available corresponding CIs. Replications that failed to converge were excluded from the estimation-performance calculations but retained in the denominator for calculating convergence rates.

\subsection{Simulation results}
In this section, we present representative simulation results for moderate between-study heterogeneity cases, $(\sigma_0, \sigma_1) = (1.5, 2)$, as the main figures and provide results for low ($\sigma_0=1, \sigma_1=1$) and high ($\sigma_0=3, \sigma_1=3$) heterogeneity cases in the online Supplementary Material.

\begin{figure}[htbp]
    \centering
    \includegraphics[width=\textwidth]{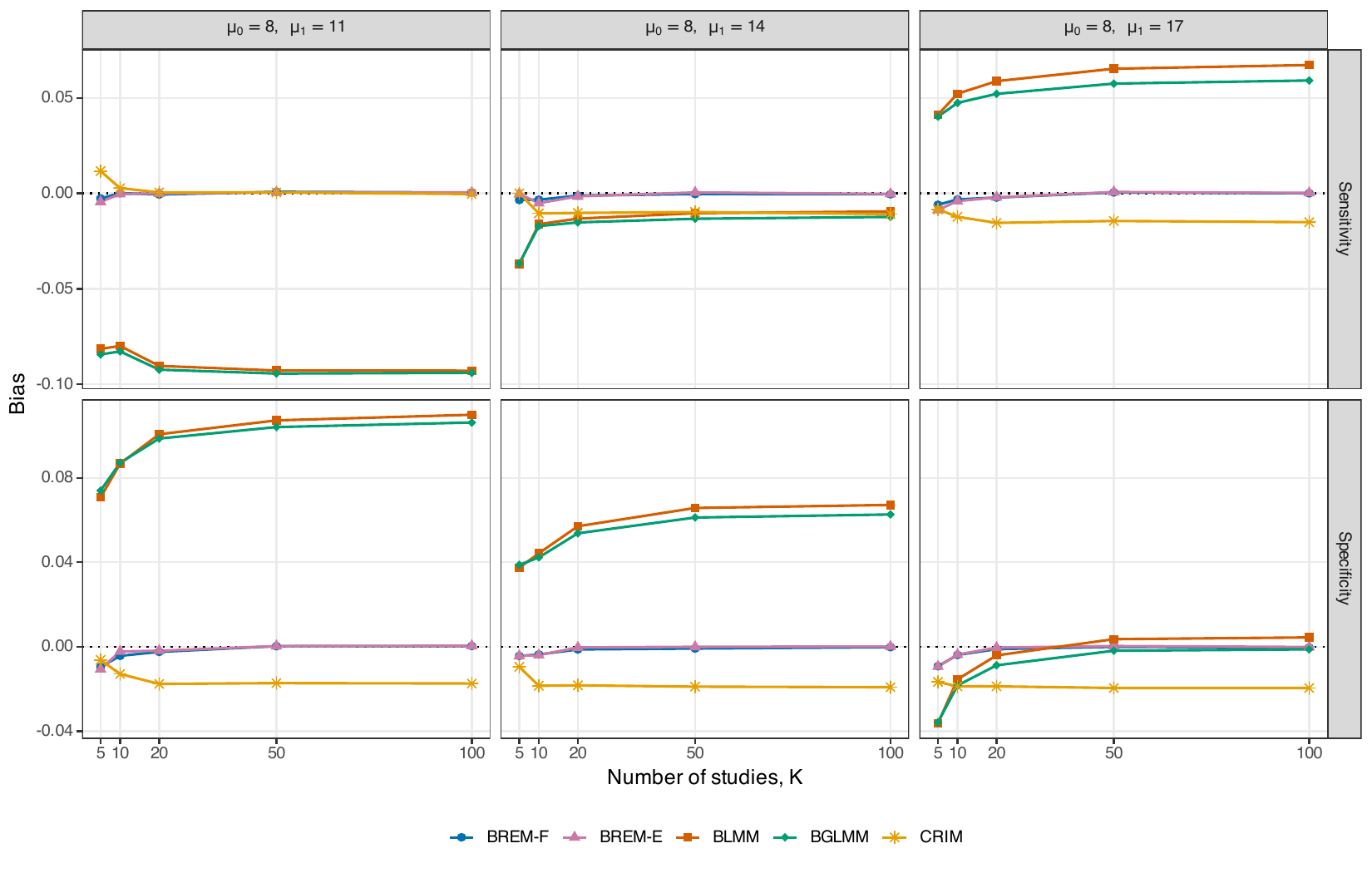}
    \caption{Bias of sensitivity and specificity of BREM-F, BREM-E, BLMM, BGLMM, and CRIM at the true marginal Youden-optimal operating point for different values of number of studies and true $(\mu_0, \mu_1)$ pairs when $(\sigma_0, \sigma_1) = (1.5, 2), (\tau_0, \tau_1) = (4, 5), \rho = -0.85, \; \text{and} \; (n_0,n_1) = (100, 150)$. }
    \label{fig:bias_selected}
\end{figure}

Figure~\ref{fig:bias_selected} compares pooled sensitivity and specificity estimates at the true marginal Youden-optimal operating point across the five methods for the setting with low within-study variability, $(\tau_0,\tau_1)=(4,5)$. BREM-F and BREM-E showed the smallest bias overall, with estimates remaining close to zero across the three biomarker-separation settings and becoming negligible as the number of studies increased. The two BREM variants behaved very similarly, suggesting little loss in accuracy from estimating $\tau_0$ and $\tau_1$ in this setting. CRIM also produced relatively small bias and was generally closer to the proposed models than to the standard bivariate methods. The standard BLMM and BGLMM approaches consistently overestimate specificity for low and moderate biomarker separation means, but underestimate it for high mean values (third panel). These standard approaches showed the opposite trend in sensitivity, underestimating it for low to moderate biomarker means (left and middle panels) and overestimating it for high biomarker means.

Additional results for bias in pooled sensitivity and specificity are depicted in Appendix Figures B.1 to B.36 in the online Supplementary Material. The proposed approaches consistently showed unbiased sensitivity and specificity across simulation scenarios. The BLMM and BGLMM overestimated sensitivity and underestimated specificity when within-study variability was high, $(\tau_0,\tau_1)=(12,25)$, regardless of the other parameters varied. The CRIM also had bias values closer to those of the proposed models under this setting. However, BGLMM and BLMM consistently overestimated specificity when the between-study heterogeneity is high, $(\sigma_0, \sigma_1) = (3, 3)$, and the CRIM overestimated it when the between-study correlation is positive ($\rho = 0.85$) and between-study heterogeneity is high.

\begin{figure}[htbp]
    \centering
    \includegraphics[width=\textwidth]{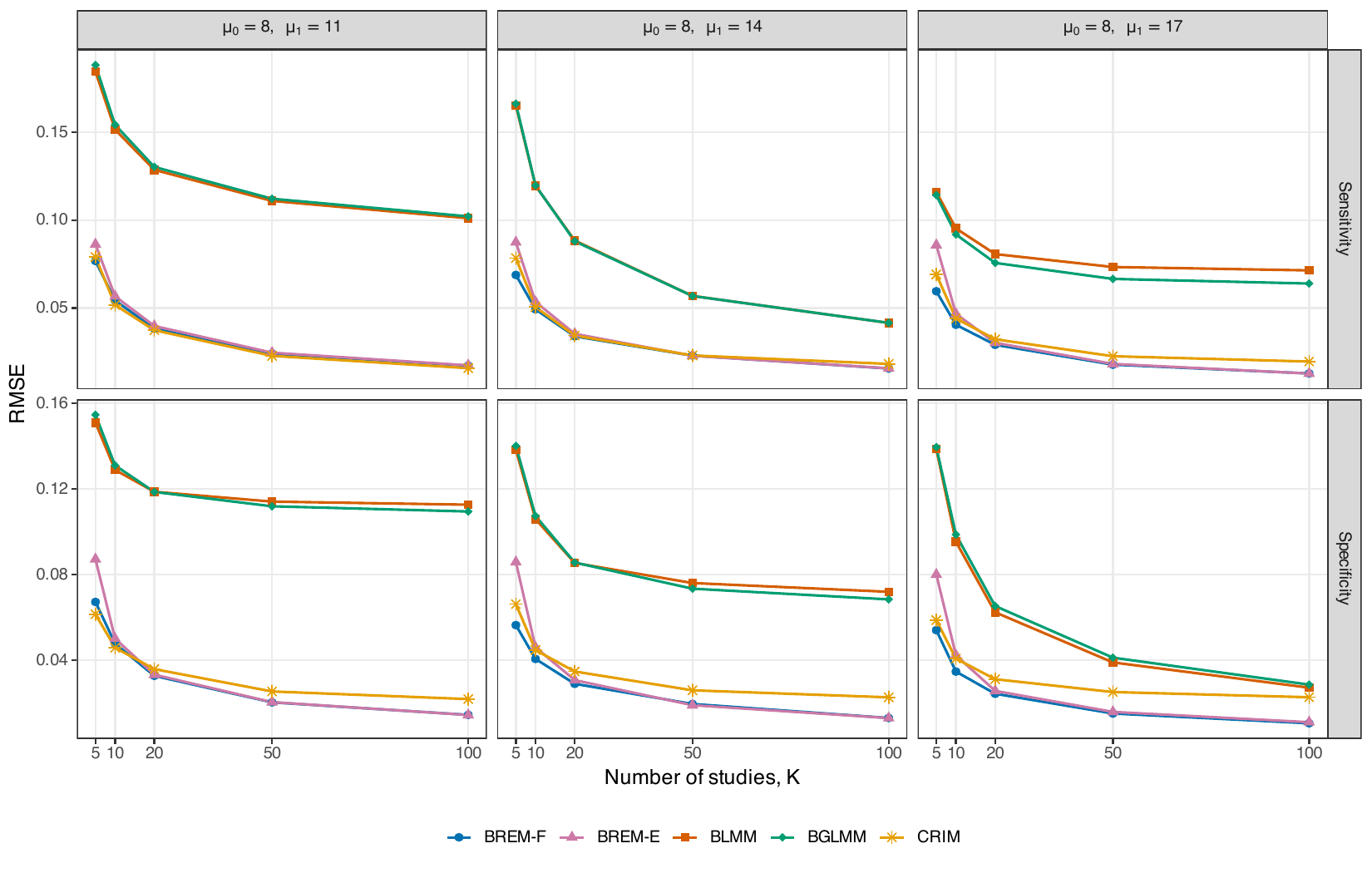}
    \caption{RMSE of sensitivity and specificity of BREM-F, BREM-E, BLMM, BGLMM, and CRIM at the true marginal Youden-optimal operating point for different values of number of studies and true $(\mu_0, \mu_1)$ pairs when $(\sigma_0, \sigma_1) = (1.5, 2), (\tau_0, \tau_1) = (4, 5), \rho = -0.85, \; \text{and} \; (n_0,n_1) = (100, 150)$.}
    \label{fig:rmse_selected}
\end{figure}

Figure~\ref{fig:rmse_selected} depicts the RMSE results for the low within-study variability setting. BREM-F generally achieved the lowest RMSE for both sensitivity and specificity, while BREM-E and CRIM also performed competitively across parameter combinations. Although the RMSE decreased with increasing numbers of studies for all methods, the proposed models and CRIM showed a clear improvement as $K$ increased. BLMM and BGLMM generally had higher RMSE than the proposed models for both sensitivity and specificity, particularly under weaker and moderate diagnostic separation, although the differences were smaller than those observed in the high within-study variability scenarios. The two standard bivariate methods showed very similar RMSE patterns throughout the selected setting. Similar trends in RMSE were observed for the low and high between-study heterogeneity settings (Appendix Figures C.1 to C.36).

\begin{figure}[htbp]
    \centering
    \includegraphics[width=\textwidth]{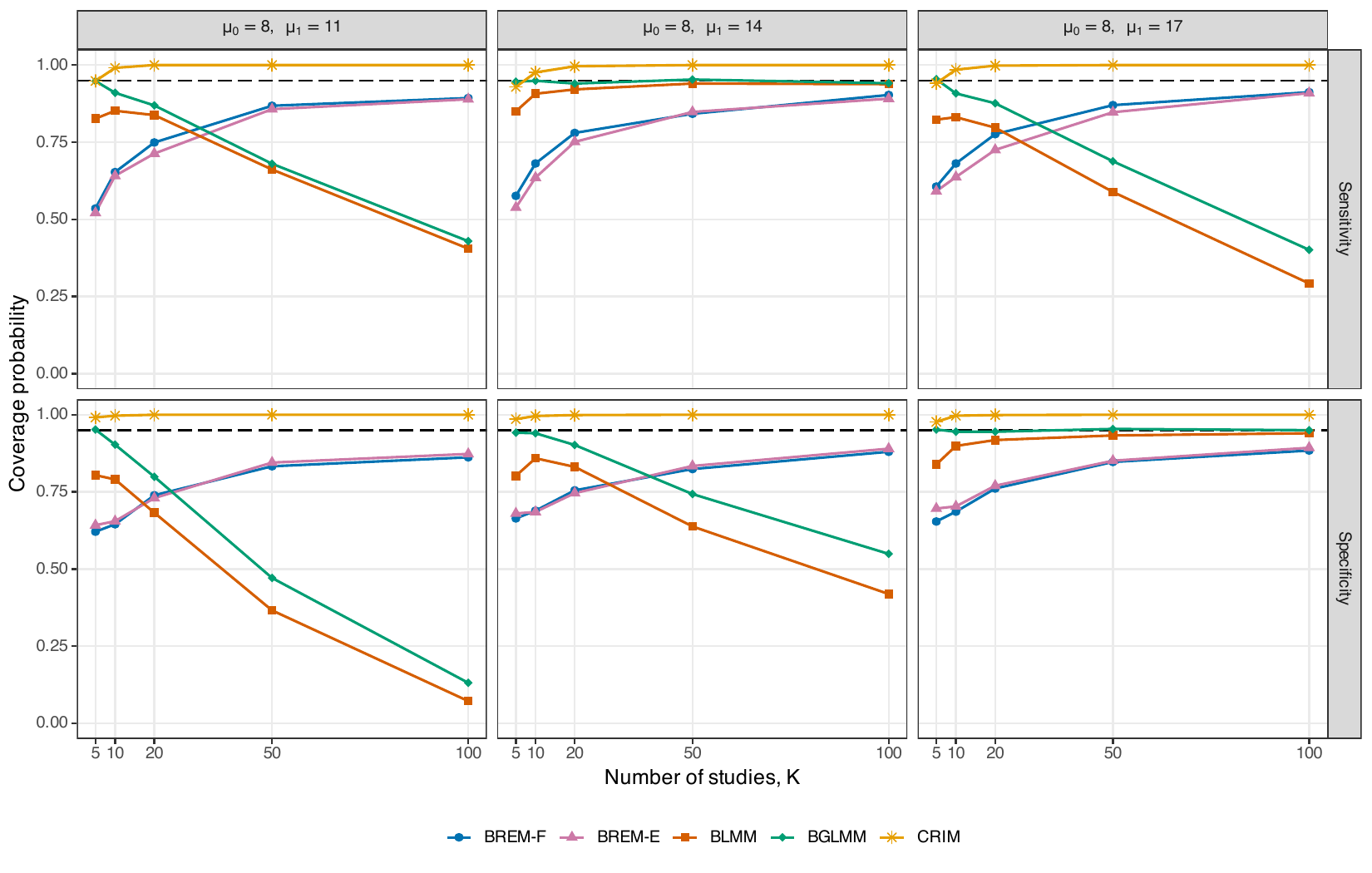}
    \caption{Coverage probability of the 95\% confidence intervals for sensitivity and specificity of BREM-F, BREM-E, BLMM, BGLMM, and CRIM at the true marginal Youden-optimal operating point for different values of number of studies and true $(\mu_0, \mu_1)$ pairs when $(\sigma_0, \sigma_1) = (1.5, 2), (\tau_0, \tau_1) = (4, 5), \rho = -0.85, \; \text{and} \; (n_0,n_1) = (100, 150)$.}
    \label{fig:coverage_selected}
\end{figure}

Figure~\ref{fig:coverage_selected} shows the 95\% empirical CPs for the low within-study variability setting. Under this setting, BREM-F and BREM-E generally produced CPs closer to the nominal 95\% level than the standard BLMM and BGLMM, although some undercoverage remained when the number of studies was small. However, coverage for both proposed models improved as $K$ increased, or remained closer to or equal to the nominal value for the other settings considered (see Appendix Figures D.1 to D.36).  Contrarily, CRIM tended to overcover, with CPs often at or above the nominal level. BLMM and BGLMM showed larger departures from nominal coverage, and their coverage frequently deteriorated as the number of studies increased, particularly in the weaker separation settings. This pattern is consistent with persistent bias combined with increasingly narrow CIs as $K$ grows. Similar patterns appeared across the other simulation scenarios we considered (Appendix Figures D).

\begin{figure}[htbp]
    \centering
    \includegraphics[width=\textwidth]{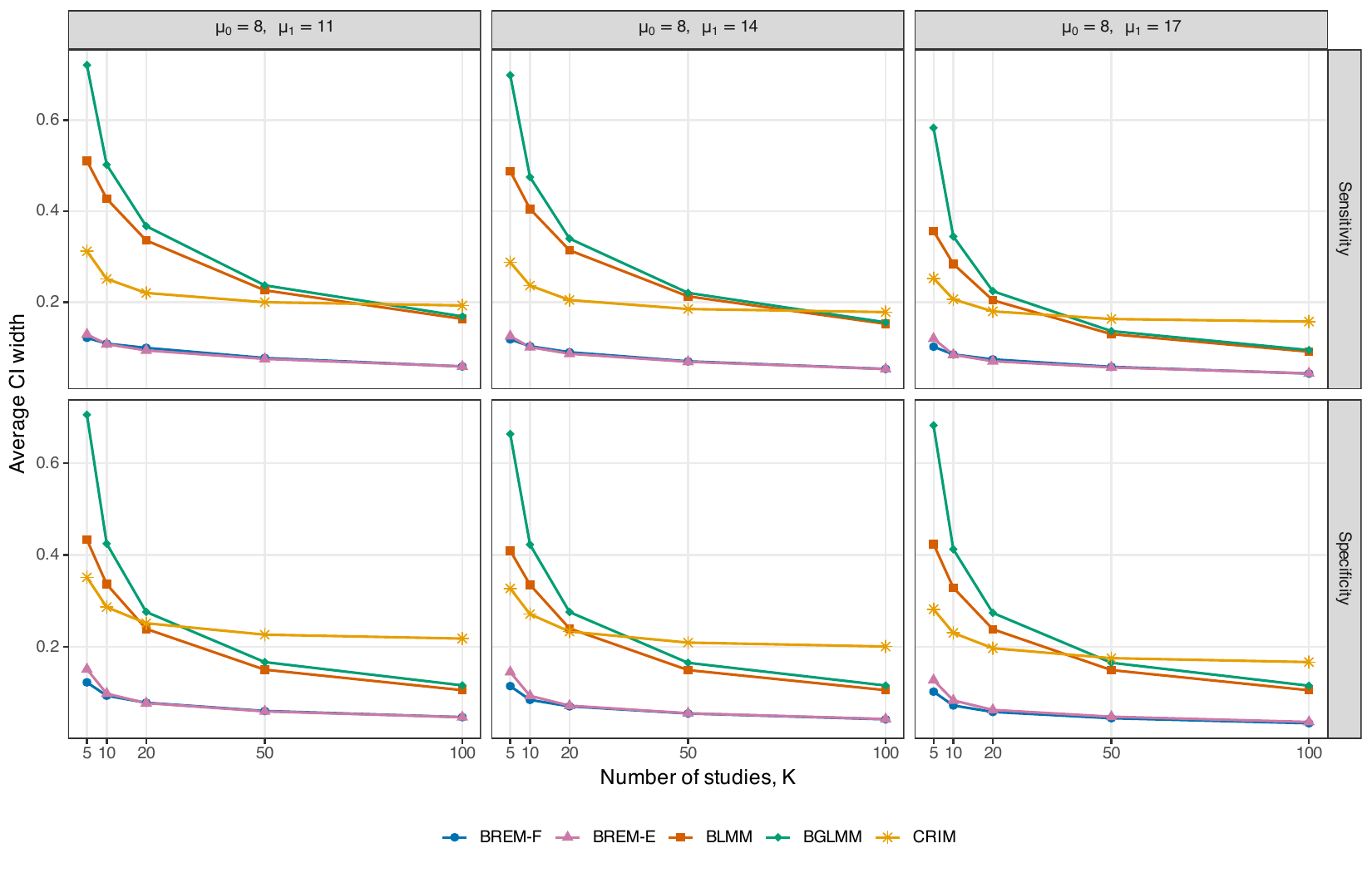}
    \caption{Average width of the 95\% confidence intervals for sensitivity and specificity of BREM-F, BREM-E, BLMM, BGLMM, and CRIM at the true marginal Youden-optimal operating point for different values of number of studies and true $(\mu_0, \mu_1)$ pairs when $(\sigma_0, \sigma_1) = (1.5, 2), (\tau_0, \tau_1) = (4, 5), \rho = -0.85, \; \text{and} \; (n_0,n_1) = (100, 150)$.}
    \label{fig:width_selected}
\end{figure}

Figure~\ref{fig:width_selected} shows the corresponding CI widths. The CI widths generally decreased as the number of studies increased for all methods. Under this setting, and when $(\tau_0, \tau_1) = (4, 5)$, the proposed BREM-F and BREM-E generally produced the narrowest CI widths, with their CI widths becoming increasingly similar as $K$ increased. Contrarily, the classical BLMM and BGLMM tended to produce wider CIs, especially when the number of studies was small, while CRIM produced comparatively wide and more In contrast, the classical BLMM and BGLMM tended to produce wider CIs, especially when the number of studies was small, while CRIM produced comparatively wide and stable CIs across values of $K$. For large within-study variances $(\tau_0=12, \tau_1=25)$, the proposed models had the narrowest CIs for specificity, although BREM-F still had the narrowest CIs for sensitivity. For this setting, the standard BLMM and BGLMM had comparable CI widths to BREM-E, while the CRIM had the widest CIs for both sensitivity and specificity (Appendix Figures E.1 to E.36).

\begin{figure}[htbp]
    \centering
    \includegraphics[width=\textwidth]{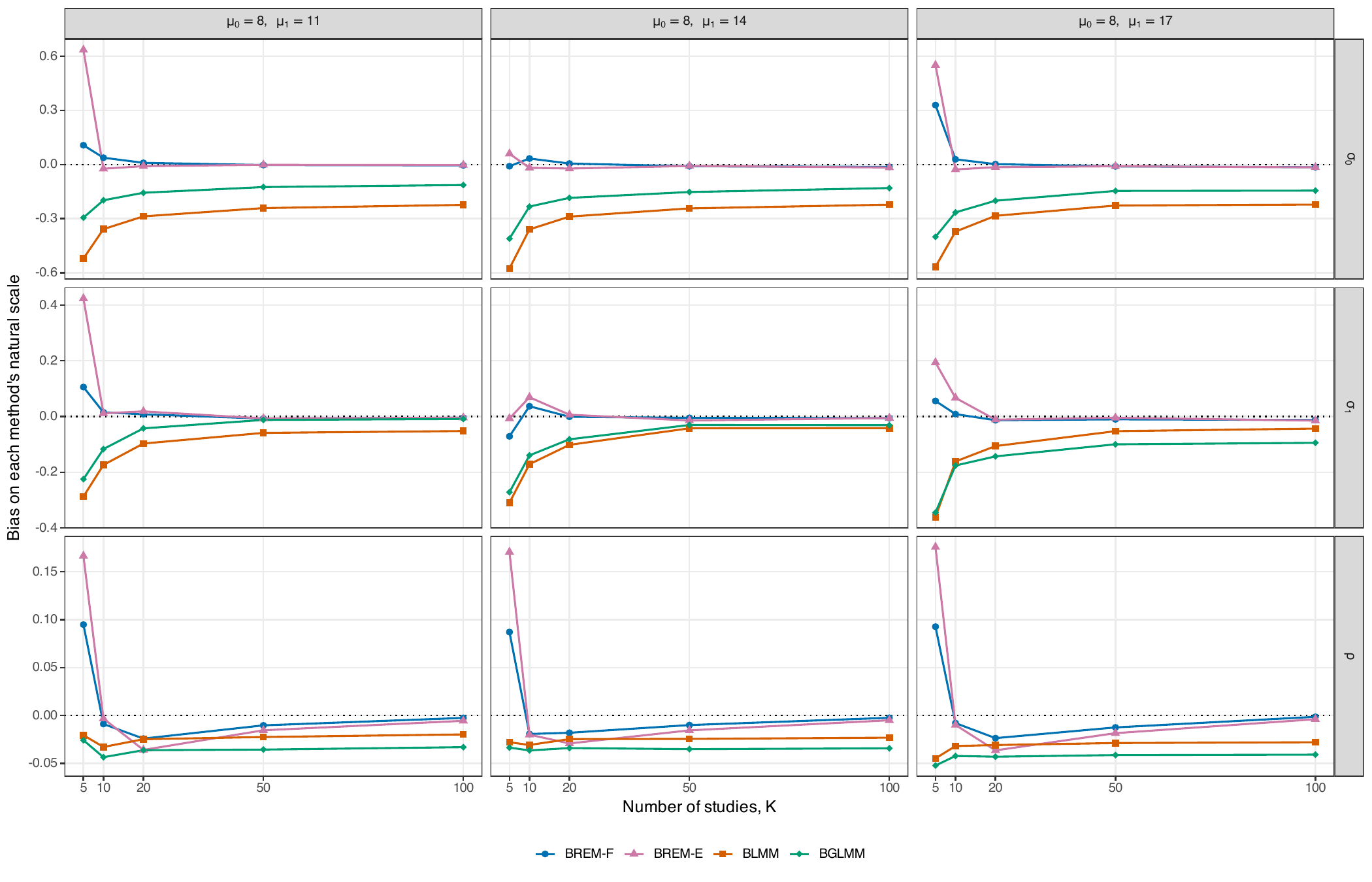}
    \caption{Bias of the between-study heterogeneity parameters on method-specific scales for BREM-F, BREM-E, BLMM, and BGLMM for different values of number of studies and true $(\mu_0, \mu_1)$ pairs when $(\sigma_0, \sigma_1) = (1.5, 2), (\tau_0, \tau_1) = (4, 5), \rho = -0.85, \; \text{and} \; (n_0,n_1) = (100, 150).$ Note: heterogeneity parameters for BREM are on the latent biomarker mean scale, and those of the BLMM and BGLMM are on the logit-transformed sensitivity and specificity scale.}
    \label{fig:bias_hete_selected}
\end{figure}

\begin{figure}[htbp]
    \centering
    \includegraphics[width=\textwidth]{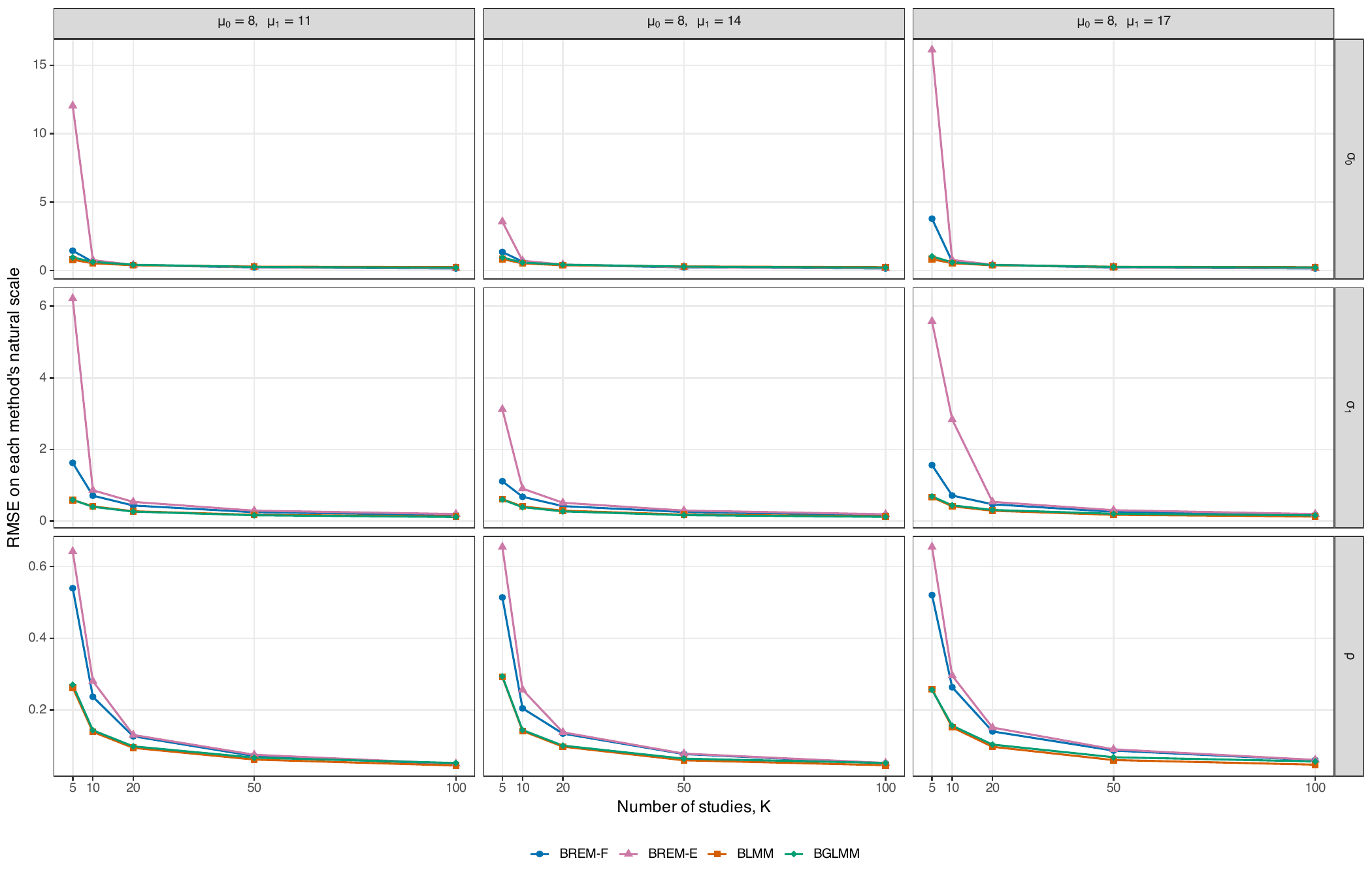}
    \caption{RMSE of the between-study heterogeneity parameters on method-specific scales for BREM-F, BREM-E, BLMM, and BGLMM for different values of number of studies and true $(\mu_0, \mu_1)$ pairs when $(\sigma_0, \sigma_1) = (1.5, 2), (\tau_0, \tau_1) = (4, 5), \rho = -0.85, \; \text{and} \; (n_0,n_1) = (100, 150).$ Note: heterogeneity parameters for BREM are on the latent biomarker mean scale, and those of the BLMM and BGLMM are on the logit-transformed sensitivity and specificity scale.}
    \label{fig:rmse_hete_selected}
\end{figure}

Figures~\ref{fig:bias_hete_selected} and \ref{fig:rmse_hete_selected} summarize estimation of the heterogeneity parameters. Because the methods parameterize heterogeneity on different scales, their numerical values should not be interpreted as estimates of the same quantities or compared directly. More specifically, BREM-F and BREM-E estimate $\sigma_0$, $\sigma_1$, and $\rho$ on the latent biomarker-mean scale, whereas BLMM and BGLMM estimate the corresponding heterogeneity parameters on the logit-transformed sensitivity and specificity scale. CRIM is not included because its specification contains a single common study-level random intercept and no study-specific random effects. The figures therefore evaluate estimation accuracy within each method-specific parameterization rather than comparing heterogeneity parameter magnitudes directly across methods.

Both the proposed models and standard approaches generally produced unbiased or near-unbiased heterogeneity estimates when the number of studies was large. Within their respective parameterizations, however, performance varied based on meta-analysis size and within-study variability ($\tau_0, \tau_1$) values. Under smaller $\tau_0$ and $\tau_1$ values (Figures~\ref{fig:bias_hete_selected}), the proposed BREM-E and BREM-F remained mostly unbiased aside from smaller meta-analyses ($K \le 10$), whereas standard models consistently produced negatively biased estimates across their parameters, with BLMM occasionally generating extreme positive bias for $\sigma _{0}$. However, these differences became much less pronounced under moderate (middle panel) and strong (right panel) diagnostic separation. Under larger within-study variance settings $(\tau_0=12, \tau_1=25)$ depicted in Appendix Figures F.1 to F.36, the standard BLMM and BGLMM were largely unbiased but tended to underestimate variance components and occasionally overestimate correlation in small meta-analyses $(K \le 10)$. Similarly, BREM-F and BREM-E yielded estimates close to their true values, with minor biases in variances and correlations; for example, BREM-E overestimated variances for small $K$, which approached zero as meta-analysis size increased.

The RMSE results in Figure~\ref{fig:rmse_hete_selected} similarly improved as the number of studies and participants increased, the between-study heterogeneity decreased, or the between-study correlation became negative and stronger. The methods generally produced comparable RMSEs for the heterogeneity parameters in this setting, although estimation varied considerably when $K$ was small. For example, BREM-E occasionally showed larger RMSE for small meta-analyses, reflecting the additional uncertainty associated with jointly estimating $\tau_0$ and $\tau_1$, while BLMM showed particularly large RMSE for $\sigma_0$ in some settings. For larger within-study variance scenarios (Appendix Figures G.1 to G.36), the RMSEs were stable for all models compared to the smaller variance settings, and the highest RMSE values were yielded by the BREM-E only when the number of studies was five.

We also investigated the models' convergence rates, which are shown in Appendix Figures H.1 to H.36 for the settings considered in our simulation study. Overall, both proposed models, BREM-E and BREM-F, achieved a 100\% average convergence rate across the simulation scenarios, compared with 96.97\% for BLMM, 99.99\% for BGLMM, and 98.16\% for CRIM.

\section{Illustrative examples} \label{S5}
This section demonstrates the proposed and classical models using the two real-life datasets introduced in Section \ref{S2}. The original datasets contained multiple reported thresholds for several studies. For BREM-F, BREM-E, BLMM, and BGLMM, we selected one threshold per study corresponding to the largest observed Youden index,
$
J(t)=Se(t)+Sp(t)-1,
$
\citep{youden1950index}
so that these four methods were fitted to the same set of study-level two-by-two tables. This produced six and 29 study-specific two-by-two tables for the prostate 4K and FENO datasets, respectively. For BREM-F and BREM-E, we reported the fitted marginal sensitivity and specificity at the corresponding global marginal Youden-optimal threshold. Because CRIM is designed to accommodate multiple reported thresholds within a study, we fitted the model using all available threshold-specific two-by-two tables from each dataset rather than restricting the analysis to the single Youden-selected cutoff per study. Finally, for BREM-F, the within-study standard deviations were fixed at
$
(\tau_0,\tau_1)=(4,5),
$
while BREM-E estimated the common within-study standard deviations jointly with the remaining model parameters.

\subsection{Prostate 4K dataset}
We first applied the five methods to the prostate cancer 4K biomarker dataset. Table~\ref{tab:prostate_4k_comparison} summarizes the sensitivity and specificity estimates from the five methods. The standard BLMM and BGLMM, which pool sensitivity and specificity across studies regardless of the underlying thresholds reported in each primary study, yielded nearly identical operating points with high sensitivity and significantly lower specificity. Compared with the threshold-explicit approaches, the standard approaches' specificity estimates were lower by up to 25\%. In contrast, the threshold-dependent methods produced more balanced or specificity-favouring summaries. In particular, the CRIM yielded the highest point specificity alongside moderate sensitivity. Although BLMM and BGLMM yielded nearly identical point estimates, BGLMM produced wider CIs for both sensitivity and specificity. Among the threshold-based models, CRIM showed substantially wider uncertainty, particularly for sensitivity, nearly double that of BREM-F and BREM-E.

\begin{table}[htbp]
\centering
\caption{Comparison of sensitivity and specificity estimates for the prostate 4K dataset across five meta-analytic methods.}
\label{tab:prostate_4k_comparison}
\begin{tabular}{lcccc}
\toprule
Model
& Sens (95\% CI)
& Spec (95\% CI)
& Sens CI Width
& Spec CI Width \\
\midrule

BREM-F
& 0.687 (0.634, 0.819)
& 0.789 (0.721, 0.830)
& 0.185
& 0.109 \\

BREM-E
& 0.793 (0.683, 0.868)
& 0.775 (0.679, 0.873)
& 0.185
& 0.194 \\

BLMM
& 0.863 (0.811, 0.902)
& 0.582 (0.495, 0.664)
& 0.091
& 0.169 \\

BGLMM
& 0.866 (0.792, 0.916)
& 0.582 (0.469, 0.687)
& 0.124
& 0.218 \\

CRIM
& 0.713 (0.516, 0.861)
& 0.835 (0.704, 0.922)
& 0.345
& 0.218 \\

\bottomrule
\end{tabular}
\end{table}

\begin{figure}[htbp]
    \centering
    \hfill
    \begin{subfigure}{0.49\textwidth}
        \centering
        \includegraphics[width=1.05\textwidth]{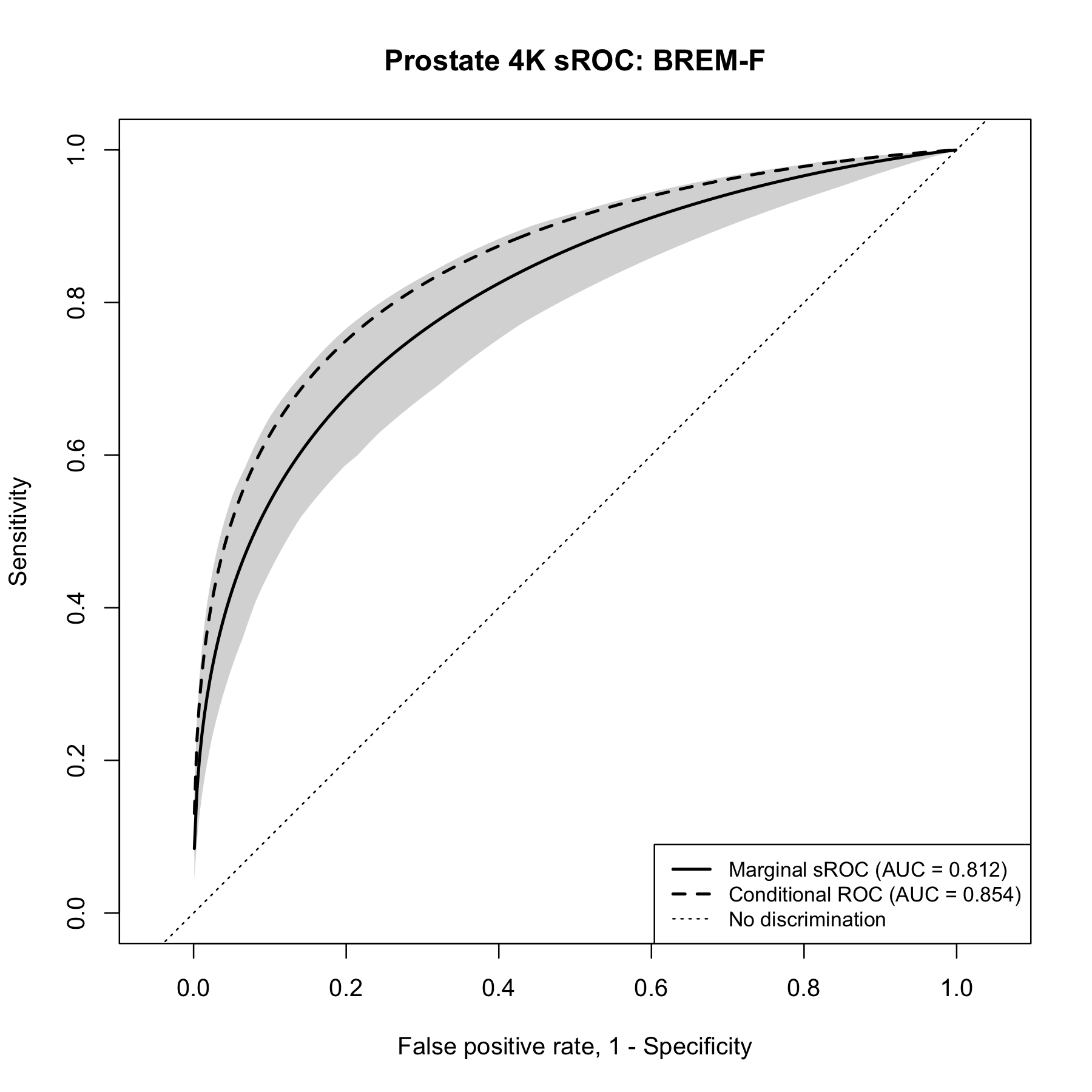}
        \caption{Fitted marginal SROC curve for prostate 4K.}
        \label{fig:4k_band_F}
    \end{subfigure}
    \hfill
    \begin{subfigure}{0.49\textwidth}
        \centering
        \includegraphics[width=1.05\textwidth]{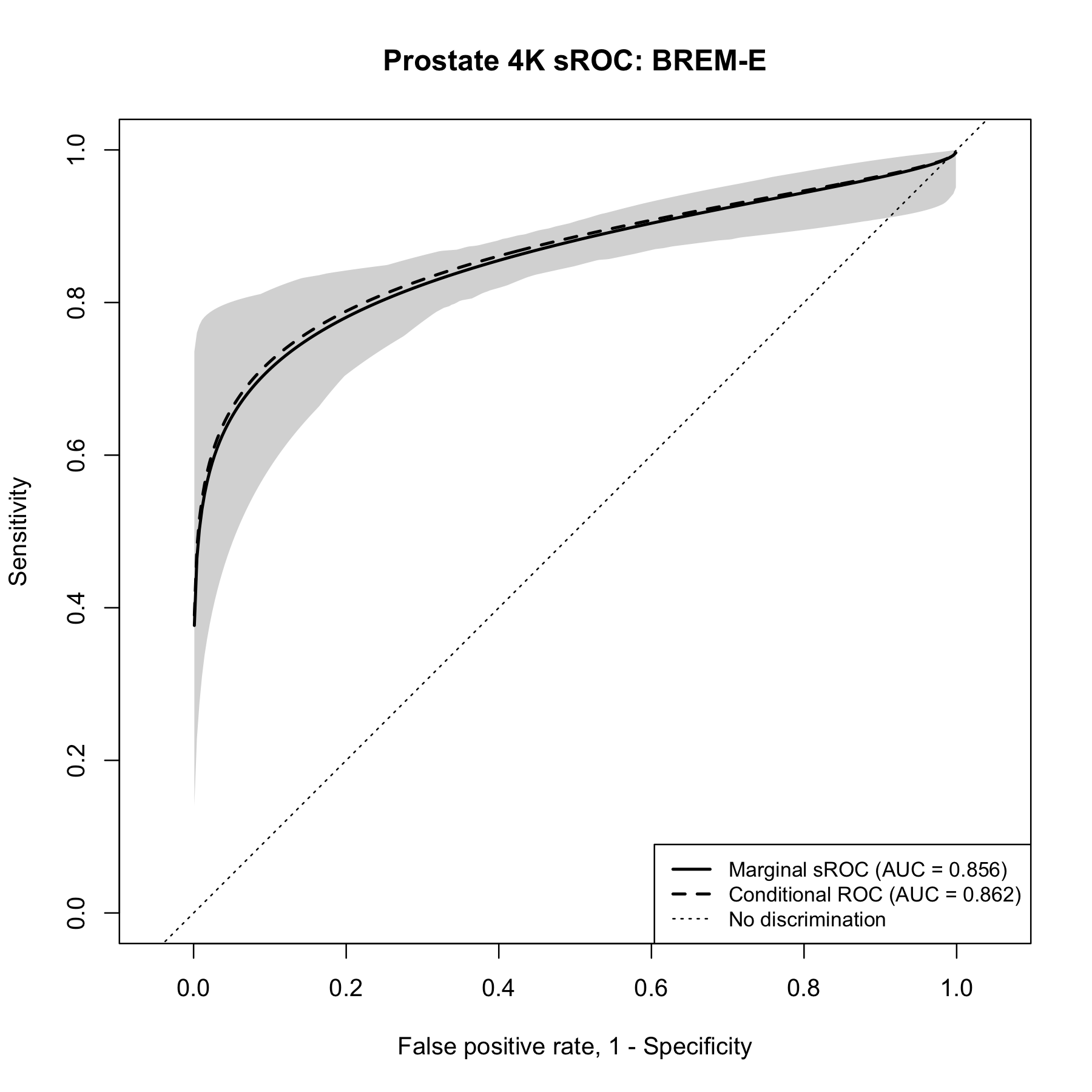}
        \caption{Fitted marginal SROC curve for prostate 4K.}
        \label{fig:4k_band}
    \end{subfigure}

    \caption{Fitted marginal SROC curve for the prostate 4K dataset with a 95\% bootstrap point-wise confidence band under the BREM-F (a) and BREM-E (b) models.}
    \label{fig:roc_result_F}
\end{figure}

Figures~\ref {fig:4k_band_F} and~\ref{fig:4k_band} present the fitted conditional ROC curve and marginal SROC curve with a 95\% bootstrap pointwise confidence band under the BREM-F and BREM-E models, respectively. The fitted ROC and SROC curves lie above the no-discrimination line, which indicates useful overall discrimination of the 4K biomarker. The marginal SROC curve is below the conditional ROC curve due to additional between-study heterogeneity. Compared with BREM-F, BREM-E achieves higher marginal discrimination $(\text{AUC} = 0.856 \ \text{vs} \ 0.812)$ with a steeper rise at low false-positive rates, and shows virtually no gap between its conditional and marginal curves. However, whereas BREM-F maintains a relatively uniform confidence band that tapers smoothly toward $(0,0)$ and $(1,1)$, BREM-E is tightly estimated in the central region $(\text{FPR} \approx 0.2 \ \text{to} \ 0.6)$ but widens sharply at the boundaries, particularly near $\text{FPR} \approx 0$, reflecting greater extrapolation uncertainty at extreme thresholds.

\subsection{FENO dataset}

Next, we applied the five methods to the FENO dataset. Table~\ref{tab:schneider_comparison} summarizes the sensitivity and specificity estimates from the five meta-analytic methods. The BLMM and BGLMM produced similar pooled estimates, particularly for specificity, alongside the tightest CI for specificity. BREM-F gave a similar sensitivity but lower specificity, whereas BREM-E produced higher specificity at the expense of lower sensitivity. The
CRIM estimates were closer to BREM-E. Moreover, BREM-E had the widest CIs for both sensitivity and specificity as well as CI asymmetry, particularly a strongly right-skewed sensitivity interval and left-skewed specificity interval.

\begin{table}[htbp]
\centering
\caption{Comparison of sensitivity and specificity estimates for the FENO dataset across five meta-analytic methods.}
\label{tab:schneider_comparison}
\begin{tabular}{lcccc}
\toprule
Model
& Sens (95\% CI)
& Spec (95\% CI)
& Sens CI Width
& Spec CI Width \\
\midrule

BREM-F
& 0.662 (0.568, 0.737)
& 0.735 (0.654, 0.808)
& 0.169
& 0.154 \\

BREM-E
& 0.553 (0.486, 0.708)
& 0.918 (0.754, 0.940)
& 0.222
& 0.186 \\

BLMM
& 0.679 (0.589, 0.758)
& 0.831 (0.775, 0.876)
& 0.169
& 0.101 \\

BGLMM
& 0.668 (0.584, 0.743)
& 0.830 (0.773, 0.874)
& 0.159
& 0.101 \\

CRIM
& 0.531 (0.438, 0.623)
& 0.864 (0.803, 0.911)
& 0.185
& 0.108 \\

\bottomrule
\end{tabular}
\end{table}

\begin{figure}[htbp]
    \centering
    \hfill
    \begin{subfigure}{0.49\textwidth}
        \centering
        \includegraphics[width=1.05\textwidth]{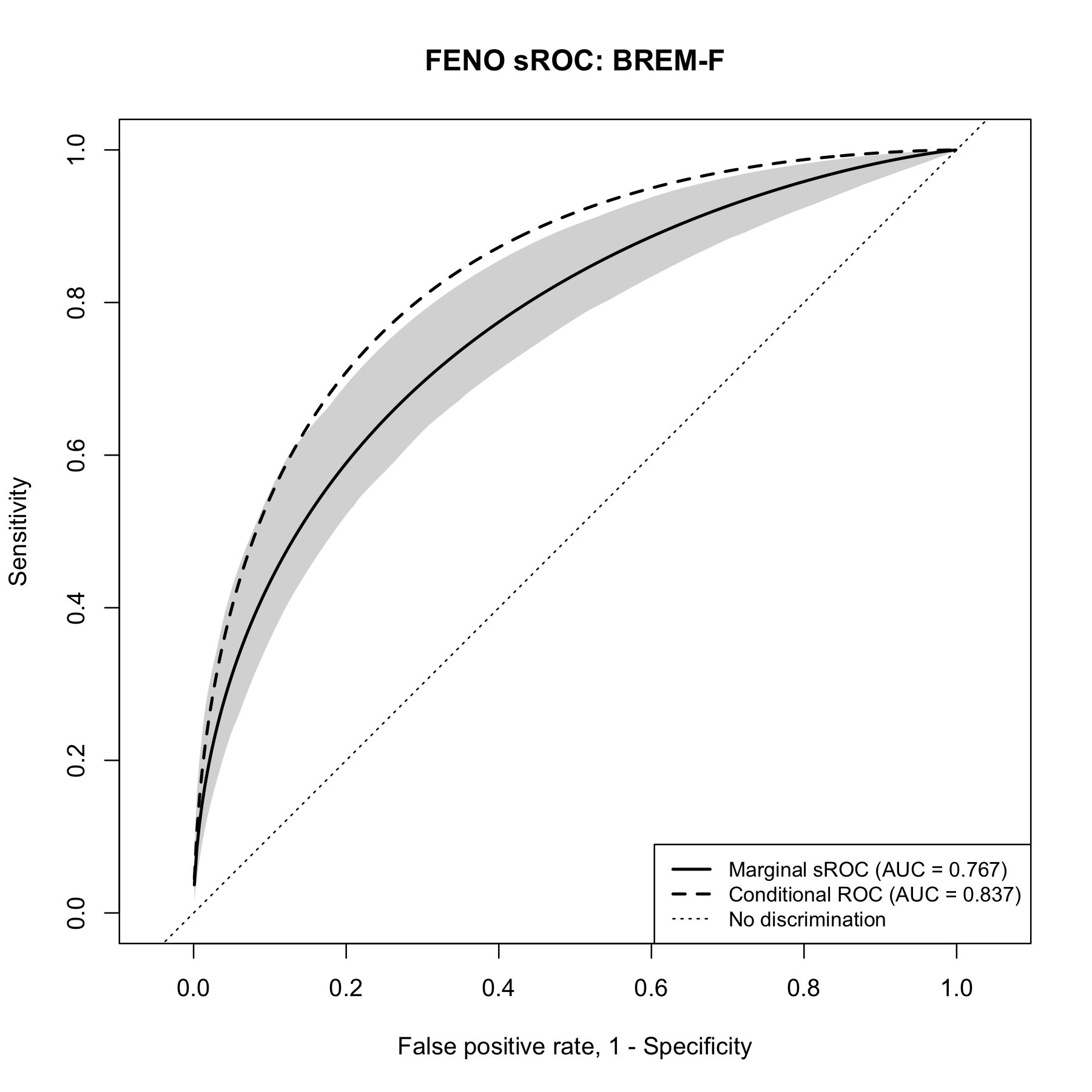}
        \caption{Fitted marginal SROC curve for FENO.}
        \label{fig:feno_band_F}
    \end{subfigure}
    \hfill
    \begin{subfigure}{0.49\textwidth}
        \centering
        \includegraphics[width=1.05\textwidth]{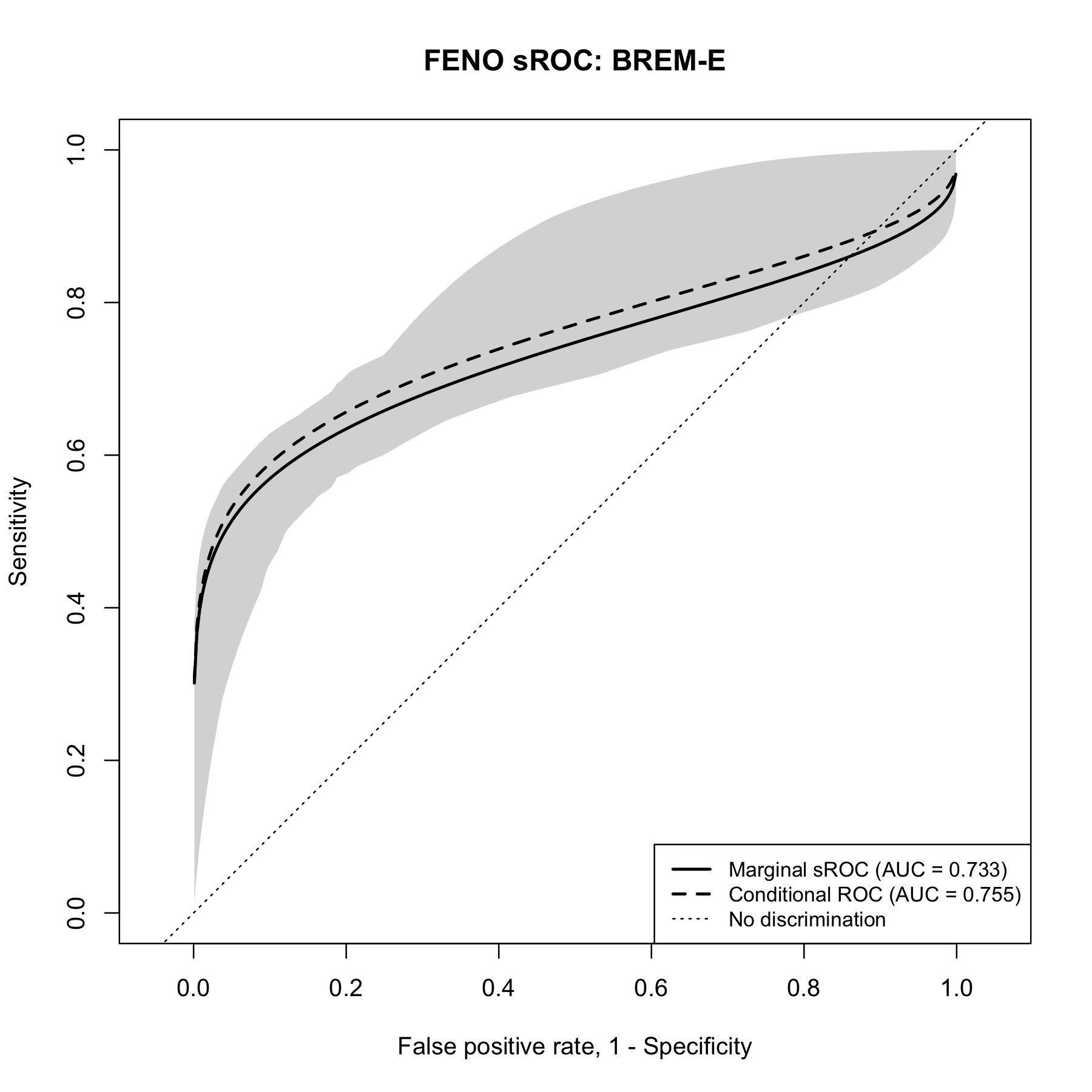}
        \caption{Fitted marginal SROC curve for FENO.}
        \label{fig:feno_band}
    \end{subfigure}

    \caption{Fitted marginal SROC curve for the FENO dataset with a 95\% bootstrap point-wise confidence band under the BREM-E (a) and BREM-E (b) models.}
    \label{fig:roc_result}
\end{figure}

Figures~\ref{fig:feno_band_F} and~\ref{fig:feno_band} show the fitted conditional ROC and marginal SROC curves with a 95\% bootstrap pointwise confidence band under BREM-F and BREM-E, respectively. Across most of the false-positive rate spectrum, the fitted curves lie above the no-discrimination line, indicating that the FENO test has useful overall discriminatory ability, with the marginal SROC curve lying below the conditional ROC curve due to between-study heterogeneity. The confidence band for BREM-E is wider than that for BREM-F, reflecting greater uncertainty in the estimated within-study variability. Compared with the prostate 4K example, its confidence band is wider, indicating greater heterogeneity in the FENO dataset and a broader range of reported cutoffs. Moreover, BREM-F achieved higher diagnostic discrimination than BREM-E, with marginal $\text{AUC} = 0.767$ vs $0.733$, a larger conditional-to-marginal gap, and a smooth, concave curve with a narrow, well-behaved confidence band across the entire range. In contrast, BREM-E rose sharply at low false-positive rates, consistent with its high specificity (Table~\ref{tab:schneider_comparison}), before flattening out, and suffered from wide bootstrap uncertainty at both low and high false-positive rates (including a slight dip below the no-discrimination line near $\text{FPR} > 0.85$), reflecting substantial extrapolation instability at extreme thresholds.

\section{Discussion and conclusion} \label{S6}
We proposed a one-stage binormal random-effects model (BREM) for the meta-analysis of DTA studies with explicitly reported numerical thresholds. Unlike conventional bivariate models that treat sensitivity and specificity as the primary study-level outcomes, BREM models an underlying continuous diagnostic biomarker and treats the observed binary test result as the consequence of applying a study-specific threshold. This formulation allows the original two-by-two table counts to be modelled directly through a binomial likelihood while separating threshold-related variation from
between-study variation in the latent biomarker means. We considered two versions of the proposed model: BREM-F, in which the within-study biomarker standard deviations are treated as prespecified, and BREM-E, in which these parameters are estimated jointly with the remaining model parameters.

Our extensive simulation study showed that both BREM variants generally estimated threshold-specific sensitivity and specificity accurately, with bias and RMSE decreasing as the number of studies increased. BREM-F and BREM-E performed similarly on the accuracy measures in many settings, suggesting that estimating within-study scale parameters need not substantially reduce accuracy when sufficient information is available. However, BREM-E showed greater uncertainty and more difficulty estimating heterogeneity parameters, particularly the random-effects correlation, when the number of studies was small. BREM-F was generally more stable in these small-meta-analysis settings. Compared with BLMM and BGLMM, the two proposed BREM variants generally produced smaller bias and RMSE for threshold-specific sensitivity and specificity in the selected simulation settings. The CRIM method was typically more competitive with BREM than the standard bivariate methods. Its confidence intervals were generally conservative, despite not incorporating between-study heterogeneity, with empirical coverage often above the nominal level. In contrast, BLMM and BGLMM sometimes retained systematic bias as the number of studies increased, so increasingly narrow confidence intervals could lead to substantial undercoverage. We have also illustrated the methods via real-life datasets. In both the prostate 4K and FENO examples, BLMM and BGLMM provided pooled sensitivity--specificity operating points that could not be linked to a specific numerical cutoff. BREM-F and BREM-E instead produced threshold-specific sensitivity and specificity estimates together with conditional ROC and marginal SROC summaries. 

These findings are broadly consistent with previous methodological studies showing that methods incorporating numerical threshold information can
provide sensitivity and specificity over a range of cutoffs rather than only a single pooled operating point.\citep{steinhauser2016modelling,zapf2021meta,zapf2024meta} For example, \citet{steinhauser2016modelling} reconstructed the underlying test-value distributions using transformed threshold-specific accuracy
measures and linear mixed-effects regression, allowing estimation of an SROC curve and an optimal threshold. More recent comparisons have shown that no multiple-threshold approach is uniformly best and that relative performance depends on the underlying test-value distribution, heterogeneity, random-effects correlation, and threshold considered.\citep{zapf2024meta}

An important advantage of the proposed BREM is the interpretability of the resulting summaries. The fitted model provides sensitivity and specificity as explicit functions of a numerical threshold, rather than only a pooled operating point that cannot be assigned to a particular cutoff as in standard methods. It also produces conditional ROC and marginal SROC curves with closed-form expressions, together with analytically available conditional and marginal AUCs. Also, unlike \citet{steinhauser2016modelling}, which first transforms threshold-specific accuracy estimates and then applies linear mixed-effects models, the BREM models the observed two-by-two table counts directly using binomial likelihoods. This preserves the within-study sampling structure and avoids relying on approximate normality of estimated sensitivity and specificity. The proposed BREM is also transformation-invariant, which is especially useful for constructing ROC and SROC curves.

Some limitations should be acknowledged. First, although BREM-E allows the within-study variability ($\tau_0$ and $\tau_1$) to be estimated rather than fixed, these parameters may still be weakly informed when the number of studies is small or when the observed thresholds span only a limited range. The simulation results showed that this additional flexibility can lead to greater uncertainty in small meta-analyses, particularly for the heterogeneity and correlation parameters. In such settings, BREM-F may provide a more stable alternative
when reasonable external information about the within-study biomarker scale is available. Second, BREM-F, BREM-E, BLMM, and BGLMM were fitted to one Youden-selected cutoff per study in the real-data applications. This selection discards additional within-study threshold information and does not account for the dependence among multiple two-by-two tables derived from the same participants. Selection of the cutoff with the largest observed Youden index may also introduce optimism because the same data are used for selection and estimation.\citep{levis2017selective,youden1950index}
Although CRIM was able to use all reported thresholds, the current BREM formulation does not yet model multiple thresholds from the same study jointly. An important extension would therefore be to incorporate all available thresholds using an appropriate multinomial or ordinal likelihood that preserves the dependence among nested threshold counts.

In conclusion, the proposed BREM provides a one-stage framework for incorporating numerical threshold information into DTA meta-analysis. Its main strength is that it links the observed two-by-two tables to an interpretable continuous biomarker model, yielding sensitivity, specificity, ROC, SROC, and AUC
summaries that are explicitly indexed by threshold. Extensive simulation results show that both BREM-F and BREM-E can provide accurate threshold-specific
inference, with BREM-F offering greater stability in small meta-analyses and BREM-E providing greater flexibility when the within-study biomarker scale
is unknown. The real-data examples further show the value of reporting diagnostic performance relative to clinically meaningful numerical cutoffs. Our BREM is therefore most useful when numerical thresholds are available, the latent binormal assumption is scientifically reasonable, and threshold-based interpretation is central to the meta-analysis.

\paragraph{Acknowledgments.}
The authors are grateful for the computing facilities provided by the Faculty of Mathematics at the University of Waterloo.

\paragraph{Funding Statement.}
ZFN would like to acknowledge funding from the Natural Sciences and Engineering Research Council of Canada (NSERC), grant number RGPIN-2024-04652.

\newpage 
\bibliographystyle{unsrtnat}
\bibliography{References}  






\end{document}